\documentclass[11pt]{article}
\usepackage[T1]{fontenc}
\usepackage[utf8]{inputenc}
\usepackage{lmodern,microtype,amsmath,amssymb,mathtools,bm,mathrsfs}
\usepackage[a4paper,margin=25mm]{geometry}
\usepackage{booktabs,tabularx,array,enumitem,xcolor,placeins,float}
\usepackage{tikz}
\usetikzlibrary{arrows.meta,positioning}
\usepackage[numbers,sort&compress]{natbib}
\usepackage[colorlinks=true,linkcolor=blue!45!black,citecolor=blue!45!black,urlcolor=blue!45!black]{hyperref}
\usepackage[nameinlink,noabbrev]{cleveref}
\hypersetup{pdftitle={Developing AI Research Systems Through Scientific Discovery: The Cosmological Wavefunction as a Laboratory},
 pdfauthor={Jiajie Mei},
 pdfsubject={AI-assisted research on Born--Infeld and Yang--Mills cosmological wavefunctions},
 pdfkeywords={cosmological wavefunctions, Born-Infeld, scalar QED, AI scientific discovery}}
\setlist{nosep,leftmargin=*}
\newcommand{\bk}{\mathbf k}

\newcommand{\bK}{\mathbf K}

\newcommand{\bA}{\mathcal A}
\newcommand{\id}{\mathbf 1}

\newcommand{\ang}[2]{\langle #1\,#2\rangle}
\newcolumntype{Y}{>{\raggedright\arraybackslash}X}
\title{\textbf{Developing AI Research Systems}\\
       \textbf{Through Scientific Discovery}\\[0.45em]
       {\large\itshape The Cosmological Wavefunction as a Laboratory}}
\author{Jiajie Mei\\[0.4em]
  {\small Institute of Physics, University of Amsterdam}\\
  {\small 1098 XH Amsterdam, The Netherlands}}
\date{}
\begin{document}
\maketitle
\begin{abstract}
In open-ended scientific research, the problem may be well defined, while the
mathematical structures worth discovering and the criteria for meaningful progress
are not known in advance. We explore how AI research systems can pursue such
questions, and how scientific investigations can help develop these systems, using
cosmological wavefunctions as a laboratory. In an exploratory investigation of
Born--Infeld electrodynamics, we developed the organization of AI research teams
through ongoing scientific work. The investigation produced a new all-multiplicity
two-minus wavefunction and demonstrated how an AI team could carry a substantial
scientific problem to meaningful closure. A subsequent investigation of
cosmological BCFW recursion revealed a complementary capability: a Main Agent used
scientific understanding developed through sustained dialogue with the researcher
to guide subsequent research decisions, revise unsuccessful approaches, and deliver
a scientifically meaningful result. Together, these experiences illustrate how
scientific understanding can shape the continuing work of AI research systems,
while the demands of genuine scientific discovery can guide the development of new
research practices.
\end{abstract}

\clearpage
\begingroup
\small
\setlength{\parskip}{0pt}
\tableofcontents
\endgroup
\clearpage
\section{Introduction}

Recent AI-assisted advances in mathematics and theoretical physics have demonstrated
remarkable capabilities on demanding scientific problems, particularly when a
precise target provides a clear criterion of
success~\cite{OpenAI2026NavierStokes,Claude2026Modular,Claude2026HawkingPage}. Yet
frontier research often involves a different kind of uncertainty. The physical
observable may be well defined, while the organizing principle that would make it
intelligible---and even the most valuable question to ask next---remains unknown.
How can we pursue such investigations with AI, when recognizing a meaningful
scientific advance is itself part of the discovery process?

The modern scattering-amplitude program illustrates why this distinction matters.
Its advances have not merely produced more efficient calculations; new recursive and
geometric descriptions have changed how we understand quantum field
theory~\cite{Britto2005Recursion,ArkaniHamedTrnka2014,ArkaniHamedBaiLam2017}.
Cosmological wavefunctions offer a related frontier. They describe the quantum state
of fields in an expanding universe, retaining important connections to scattering
amplitudes while containing additional information associated with the cosmological
background and its boundary. We seek structures that make this information
calculable and physically intelligible, without knowing in advance which principles
will organize it or how familiar amplitude methods must be transformed. The
challenge is not simply to calculate a well-defined quantity, but to discover a
useful way of understanding it.

That search creates a difficulty beyond the uncertainty of the answer: a
mathematically correct construction can bypass the very reason we wanted a new
construction. Consider the bootstrap of scattering amplitudes. The aim is to
determine amplitudes from physical consistency conditions, without simply returning
to the conventional Feynman-diagram calculation. A Feynman-diagram expression for
the same amplitude can satisfy the relevant conditions, but offering it as the
solution to a bootstrap problem does not accomplish the intended reconstruction. It
meets a local requirement while missing the scientific purpose. We have repeatedly
encountered versions of this problem in AI-assisted research: when a difficult route
stalls, an answer may be technically valid while no longer advancing the question
that motivated the work.

This gap matters in practice as AI accelerates the production of calculations,
conjectures, and candidate explanations. A recent survey found that 46\% of
respondents who reported saving time with AI spent more than a quarter of that saved
time checking its outputs~\cite{Codreanu2026Science}. Such verification is
essential, but a checked result can still leave the original scientific aim unmet.
Adding a critic may improve confidence in a calculation without answering whether
that calculation was worth doing, or what should follow from it. The growing
challenge is therefore not just to verify more outputs, but to make scientific
judgment effective throughout a continuing investigation: recognizing what a result
establishes, deciding whether it answers the question, and determining what to
pursue next.

We approach this as a problem of developing AI research practice through actual
science, rather than simply adding more checking agents or prescribing a finished
workflow. In our earlier human--AI investigation of scalar QED, useful
all-multiplicity expressions and finite checks preceded a more convincing physical
understanding of their representation; Section~\ref{sec:judgment-analysis} returns to this
example. We wanted to explore whether an AI research system could pursue open
scientific questions through sustained investigation, complementary approaches,
criticism, and assessment---and how that system might need to change as the research
unfolded.

For this exploratory experiment, we chose Born--Infeld electrodynamics. Flat-space
scattering amplitudes supplied an established body of results, whereas the
corresponding de Sitter wavefunction sectors were much less explored. This contrast
offered a genuine physics problem with useful prior knowledge but without an
existing general answer to reproduce. It also provided independent ways to test
calculations. Our purpose was both to investigate the physics and to learn how to
organize and develop an AI research system capable of doing so. The eventual
all-multiplicity target was not fixed at the outset; it emerged after the initial
investigations revealed a promising helicity sector.

The most striking outcome was a complete scientific result within that sector. In a
bounded investigation, an AI team obtained an explicit two-minus wavefunction at
every even multiplicity, explained its structure through canonical electromagnetic
duality, established the closure of the sector, and expressed the answer in terms of
quartic boundary paths. The team addressed criticism of its argument and compared
the formula with independent calculations from the original action at higher
multiplicities. The achievement was not merely an all-multiplicity formula. It was
the connected completion of a scientific investigation: formula, physical mechanism,
general derivation, criticism, and verification. Sections~\ref{sec:system}
and~\ref{sec:bi} describe the research organization and present the physics in
detail.

The Born--Infeld work also exposed unresolved questions about how scientific
standards are carried through a larger research system. Some parallel investigations
produced valid but insufficient answers, prompting reconsideration of what the work
had established and whether it should continue. The roles of coordination,
criticism, and scientific assessment developed through these overlapping experiences
rather than through a predetermined sequence. We subsequently brought the emerging
research practice back to an ongoing problem in cosmological BCFW recursion. Here
the intended advance was not merely a valid recurrence, but a genuinely useful
simplification. Extended discussion with the Main Agent clarified that scientific
goal and what would constitute a satisfactory result. The Main Agent then took a
more substantive role in deciding when work was ready, returning an unresolved
discrepancy to the team and contributing its own inductive argument toward an
accepted single-branch recursion. This experience made especially concrete why a
Main Agent must participate in scientific reasoning, not merely coordinate agents:
scientific judgment developed in dialogue has to guide the research that follows.
At the time of the successful delivery, however, the researcher did not yet have a
clear account of how the Main Agent had reached that result. Reconstructing the
investigation for this paper made its research process more intelligible,
revealing how the Main Agent used scientific understanding developed through
dialogue to assess proposals, redirect investigations, contribute mathematical
reasoning, and integrate the final result.

The paper therefore pursues two connected ambitions. We seek new structures and
physical understanding in cosmological wavefunctions, while actively exploring and
developing the AI research systems through which such discoveries are made. The
physics demands decisions about what matters, what has been established, and when to
continue; the resulting research experiences also reshape how the AI system is
organized and what scientific responsibilities it can carry. Previous work has
investigated AI-assisted scientific discovery~\cite{RomeraParedes2024FunSearch,Lu2024AIScientist},
multi-agent research, and iterative criticism, including the Virtual Lab,
Co-Scientist, and Kosmos~\cite{Swanson2025VirtualLab,Gottweis2026CoScientist,Mitchener2025Kosmos}.
Zhou et al.\ further study an original human--AI discovery and subsequent
rediscovery and new formula-finding tasks using PI--student research
teams~\cite{Zhou2026Hydrotope}. Our focus is the development of an AI research
system during open-ended theoretical-physics investigations: how scientific
objectives and criteria for meaningful progress evolved, how understanding
developed through sustained researcher--AI dialogue informed the Main Agent's
subsequent scientific decisions, and how the demands of discovery reshaped
research responsibilities. These observations do not establish the superiority
or general transferability of a particular workflow.

Section~\ref{sec:setting} explains why cosmological wavefunctions provide a useful
scientific laboratory. Sections~\ref{sec:system} and~\ref{sec:bi} describe the Born--Infeld
experiment and its all-multiplicity result; Section~\ref{sec:bcfw} examines the
subsequent BCFW research. Sections~\ref{sec:research-interface}
and~\ref{sec:discussion} draw on these investigations to explain how scientific
dialogue shaped research decisions and how the responsibilities of the Main Agent
developed in practice. Researchers can ask an AI agent to read
Sections~\ref{sec:research-interface} and~\ref{sec:discussion} and set up the
workflow described there. They can use it as described or adapt it to their
project through discussion with the Main Agent.

\section{The cosmological wavefunction as a laboratory}
\label{sec:setting}

\subsection{Cosmological wavefunctions and their connection to scattering amplitudes}
\label{sec:setting-physics}

The cosmological wavefunction describes a quantum state as a functional of field
configurations on a spatial slice. Let \(\varphi^I(\mathbf{x})\) denote boundary
fields, where \(I\) collectively labels field species and components; the fields
may be scalar, gauge, tensor, or mixtures of these. At conformal time \(\eta_*\),
the Bunch--Davies (BD) wavefunctional is
\begin{equation*}
\Psi_{\eta_*}[\varphi]=\langle\varphi,\eta_*|\mathrm{BD}\rangle.
\end{equation*}

The investigations below concern connected tree-level wavefunction coefficients on
a fixed four-dimensional de Sitter background,
\begin{equation}
ds^2=a^2(\eta)(-d\eta^2+d\mathbf{x}^2),
 \qquad a(\eta)=-\frac{1}{H\eta},\qquad -\infty<\eta<0.
\label{eq:metric}
\end{equation}

We select the BD initial condition by the usual tilted early-time contour and work
with the late-time boundary data at \(\eta_*\to0^-\), with the appropriate
field-dependent boundary conventions understood.

It is convenient to define the connected wavefunction coefficients through
\begin{equation}
\begin{aligned}
\Gamma_{\eta_*}[\varphi]\equiv-\log\frac{\Psi_{\eta_*}[\varphi]}{\Psi_{\eta_*}[0]}
&=\sum_{n\geq2}\frac{1}{n!}
\sum_{I_1,\ldots,I_n}
\int\prod_{a=1}^{n}\frac{d^3\mathbf{k}_a}{(2\pi)^3}\\
&\quad{}\times(2\pi)^3\delta^{(3)}\!\left(\sum_{a=1}^{n}\mathbf{k}_a\right)
\psi_{I_1\cdots I_n}(\mathbf{k}_1,\ldots,\mathbf{k}_n;\eta_*)
\prod_{a=1}^{n}\varphi^{I_a}(\mathbf{k}_a).
\end{aligned}
\label{eq:wavefunction}
\end{equation}

The quadratic term
specifies the free wavefunction, while higher coefficients encode interactions. We
suppress the overall momentum-conserving delta function in subsequent formulas.
The cosmological observables of interest here are the equal-time correlation
functions (in-in correlators), which can be obtained from the wavefunction.
In the gauge-field
examples below, the boundary variable is the transverse coordinate potential
\(A_i(\mathbf{k})\), with no external \(1/\sqrt{2k}\) factors; field- and
helicity-specific conventions are introduced where needed.

The connection to flat-space scattering amplitudes provides both a powerful
constraint and an important clue about possible structure. For the massless or
conformally coupled external modes considered below, write \(k_a=|\mathbf{k}_a|\)
and \(E=\sum_a k_a\). Spatial momentum conservation does not set \(E\) to zero:
total- and partial-energy singularities arise after analytic continuation of the
external energies. For tree-level contributions with fixed early-time scaling and a
power-law total-energy singularity, the leading relation takes the schematic
form~\cite{CosmologicalBootstrap2018}
\begin{equation}
\lim_{E\to0}E^{p_n}\psi_n
=\mathcal{N}_n\mathcal{A}^{\mathrm{flat}}_n,
\qquad p_n>0,
\label{eq:amplitude-limit}
\end{equation}
where \(\mathcal{A}^{\mathrm{flat}}_n\) is the corresponding flat-space amplitude
contribution, with its momentum-conserving delta function removed, and
\(\mathcal{N}_n\) contains normalization and phase factors. The pole order depends
on the interaction and external modes; it is not universally a simple pole. If the
corresponding amplitude vanishes, the coefficient of this leading singularity
vanishes, but the cosmological wavefunction need not. Flat-space amplitudes
therefore constrain important singular data without determining the full
wavefunction.

This relationship gives us reason to expect rich organizing principles in
cosmological wavefunctions. The scattering-amplitude program has revealed
structures that are largely hidden in conventional diagrammatic expansions, and its
methods---on-shell reasoning, recursion, factorization, and the search for useful
variables---offer concrete starting points for cosmological calculations. But the
cosmological state carries additional boundary and energy-dependent information.
Whether a familiar amplitude structure survives, requires modification, or gives
way to a genuinely new principle is a question to be discovered rather than
assumed.

Physical constraints make that search rigorous. Depending on the theory and sector,
symmetries and Ward identities, analytic singularities, factorization, locality,
and unitarity constrain candidate wavefunction coefficients. They can be used not
only to check formulas but also to bootstrap new representations: to reconstruct
results from physical requirements, expose relations among terms, or identify
building blocks that were not apparent in the original bulk calculation. A useful
representation may reveal a symmetry or physical mechanism, simplify an
all-multiplicity construction, or make a general derivation possible. Its value is
not exhausted by satisfying the constraints; the representation should advance the
physical question that motivated the construction. Candidate results can also be
compared with independent calculations from the bulk action. Such checks at
particular multiplicities are important evidence, while an all-multiplicity claim
additionally requires an argument with the corresponding general scope.

\subsection{A laboratory for developing AI research systems}
\label{sec:setting-ai-research}

Cosmological wavefunctions offer a useful setting for exploring how AI conducts
scientific research and transfers knowledge between related fields. Scattering
amplitudes provide a mature body of results, physical intuition, and powerful
computational techniques, whereas cosmological wavefunctions remain comparatively
less explored, with fewer worked examples and less established guidance about which
familiar methods carry over. This contrast creates both an opportunity and a
challenge. Amplitude methods offer promising starting points for discovering new
wavefunction structures, but their assumptions and applicability must be
reconsidered. For example, in our investigations, AI sometimes applied familiar
flat-space spinor-helicity manipulations without adequately distinguishing them
from the corresponding cosmological setting. Such difficulties are not necessarily
specific to AI: when a field is still developing and important distinctions are not
consistently explained in the literature, human researchers can encounter similar
confusion. Providing focused research notes that clarified these distinctions was
one way to supply scientific context that could not simply be taken for granted.
The challenge is therefore not just to apply existing knowledge, but to recognize
which parts of it remain valid, which require modification, and where new
understanding is needed.

At the same time, cosmological wavefunctions provide rigorous ways to assess
progress in genuinely open investigations. Their coefficients are precisely
defined, and proposed results can be tested against physical constraints,
independent bulk calculations, and general mathematical arguments. These forms of
evidence establish different things: agreement at finite multiplicities does not by
itself supply an all-multiplicity derivation, while a mathematically correct
representation need not reveal the physical structure being sought. Conversely, a
new representation may turn a collection of calculations into a general organizing
principle. This combination of established knowledge, incomplete understanding, and
independent checks allows us to investigate how an AI research system makes
scientific judgments: what it transfers from existing theories, which results it
considers meaningful, what remains to be established, and how those assessments
guide continued research.

The investigations reported below are retrospective case studies, not controlled
comparisons of AI research workflows. Our analysis draws on preserved
researcher--AI dialogues, original agent session records, research briefs and
revisions, specialist submissions, critical reviews, and mathematical and
numerical artifacts. In reconstructing the investigations, we distinguish
contemporaneous records from later summaries and interpretations, and identify
inherited scientific inputs separately from subsequent contributions.
Tables~\ref{tab:two-minus-responsibilities}--\ref{tab:bi-interventions} and
Appendix~\ref{app:bi-evidence} present selected episodes illustrating scientific
decisions, incomplete investigations, and scoped scientific delivery; they are
not intended as an exhaustive or representative sample of all agent activity.
An indexed research-data archive, to be submitted as accompanying material with
the manuscript, provides the original records and provenance needed to trace
these documented episodes to their sources.

\section{Born--Infeld as an experiment in AI research practice}
\label{sec:system}

\subsection{Born--Infeld as an AI Research Experiment}
\label{sec:bi-pilot}

We chose Born--Infeld electrodynamics as a setting in which to explore and develop an AI
research system through genuine scientific investigation. Our aim was not to test
whether AI could reproduce known results or solve a predetermined problem, but to
understand how it would pursue an open physics question: what directions it would
explore, how it would assess the significance of its findings, and whether those
assessments could guide further research. Born--Infeld offered a particularly
interesting starting point. As a spin-one effective field theory with highly constrained
interactions, it exhibits rich structures in flat-space scattering amplitudes that have
been extensively studied~\cite{RoslySelivanov2002,Cheung2018Vector,CachazoHeYuan2015}.
Yet its de Sitter wavefunctions remained unexplored, with no
existing results for the AI to reproduce. This provided an opportunity to investigate
how knowledge from scattering amplitudes could be transferred to a genuinely new
setting, without knowing in advance which structures or organizing principles might
emerge.

The exploration developed along three complementary directions, each motivated by
structures or methods already studied in flat-space scattering amplitudes: the helicity
dependence of photon wavefunctions at increasing multiplicity, the possibility of
constraining interactions through soft behavior, and relations between Born--Infeld and
other theories inspired by amplitude constructions. Rather than prescribing a single
calculation or a particular form of the answer, we used these directions to explore what
could be learned by transferring established ideas to cosmological wavefunctions. The
work involved multiple AI investigations, with teams pursuing different scientific
questions under an outer coordinator. How scientific objectives should be maintained,
how intermediate results should be assessed, and how responsibility should be divided
across this research system were themselves questions that developed during the
experiment.

The investigation began with four- and six-photon wavefunction coefficients rather than
a predetermined all-multiplicity target. At four points, an AI calculation found that
only the balanced helicity configuration was nonzero and suggested testing whether this
pattern persisted at six points. The six-point calculations revealed a more interesting
distinction. The all-plus and all-minus coefficients vanished, as did their flat-space
counterparts. Yet the wavefunction coefficient with four positive- and two
negative-helicity photons was nonzero, even though the corresponding flat-space
amplitude vanishes. These conclusions required nontrivial simplification of the
expressions obtained from the bulk calculation. The researcher encouraged the six-point
team to look for a simpler form of its results and to ask what might explain that
simplicity. Without being given a target expression, the team found a surprisingly
compact form for the nonzero two-minus coefficient. For the researcher, this was an
encouraging indication that the calculation might contain a structure worth
understanding beyond six points. He therefore selected the two-minus sector for further
investigation and asked whether its wavefunction admitted an explicit formula at every
even multiplicity. The all-multiplicity target emerged from the physics encountered
during the initial exploration, rather than being specified at the outset.

\subsection{Learning and Revising AI Research Practice}
\label{sec:workflow-history}

Pursuing these directions exposed a limitation of the research system that could not be
reduced to incorrect calculations. A team could complete a task under its stated
criteria without having advanced the scientific question that made the task worth
pursuing. In the soft-bootstrap investigation, for example, the team reported an
obstruction to one approach and closed the task, as its brief permitted. But the
researcher's question was what the soft behavior itself could teach us about the
interactions of the theory. The obstruction did not answer that question. The researcher
asked the team to retain it as a partial result and continue, and subsequently
challenged conclusions that relied on additional assumptions rather than on soft
behavior alone. The episode showed how a permissible stopping rule could end a line of
work without resolving the question that made it scientifically worthwhile. It also made
clear why sustaining an investigation required more than tracking tasks and checking
their outputs: someone had to judge what the result established and what question
remained.

The difficulty was not confined to an individual branch. As several investigations
continued, we also had to reconsider how the work was organized and who was responsible
for judging its progress. Although the outer coordinator was intended to provide a
single point of contact, the researcher was still relaying routine decisions between
conversations and checking whether some teams had active goals. During the experiment,
the coordinator took over those tasks and followed up on missing assignments. More
importantly, the researcher and coordinator agreed to set scientific objectives and
submission standards together, while branch leads retained freedom to choose their
methods and were expected to explain what their results actually established. These
adjustments were practical responses to difficulties encountered in ongoing research,
not components of a fully specified workflow imposed at the outset.

These experiences changed what we looked for in an AI research system. Coordinating
multiple investigations and checking their calculations were not enough if the
researcher still had to repeatedly decide whether each result addressed its scientific
purpose and what should happen next. The challenge was to make such assessments part of
the continuing research itself, without treating scientific objectives as fixed rules
that could anticipate every outcome. The Born--Infeld experiment did not establish that
this difficulty had been solved across its branches. It did, however, produce a striking
positive example of how much scientific responsibility an AI team could carry within a
well-defined investigation: the two-minus all-multiplicity result.

\subsection{Scientific Closure in the Two-Minus Investigation}
\label{sec:operating-cycle}

The two-minus investigation began with a scientific question selected by the researcher,
but not with a proposed all-multiplicity formula or a prescribed route to it. The outer
coordinator assembled the earlier AI-produced four- and six-point calculations,
conventions, and code, and prepared a brief requiring an explicit answer at arbitrary
even multiplicity, a general argument for its validity, and tests beyond the
multiplicities already studied. Within that scope, the branch lead organized
complementary investigations of the physical mechanism, the construction of the formula,
and independent verification. The team was therefore not starting from scratch; nor was
it merely asked to extend a known expression to more points. It had to determine what
structure made a general result possible and establish that the result answered the
researcher's question.\footnote{For the inherited six-point duality and sewing checks,
the scope of human guidance during the run, and the post-submission assessment, see
\cref{app:bi-evidence}.}

A central feature of this investigation was how the branch lead divided the scientific
responsibility. The researcher had emphasized a criterion learned from earlier work:
simplifying an expression is not by itself a scientific explanation; a useful result
should reveal why the simplification occurs or make an underlying structure manifest.
The all-multiplicity brief did not supply such an explanation. Instead, the lead
assigned three complementary tasks, summarized in
Table~\ref{tab:two-minus-responsibilities}: to seek a physical principle behind the
observed simplicity, to construct an explicit general formula, and to challenge and
independently test the proposed result. These were not three ways of performing the same
calculation. Each addressed a different requirement for a satisfactory scientific
answer.

\begin{table}[H]
\centering
\small
\begin{tabularx}{\linewidth}{@{}>{\raggedright\arraybackslash}p{.22\linewidth}>{\raggedright\arraybackslash}p{.33\linewidth}Y@{}}
\toprule
Specialist assignment &
Scientific responsibility &
Recorded contribution \\
\midrule
Physical mechanism / symmetry &
Explain \emph{why} a simple all-multiplicity structure can exist, rather than merely
simplify finite expressions. &
Established the closure of the two-minus sector under the boundary duality identity. \\
\addlinespace
General construction / formula &
Find a usable expression valid for arbitrary even multiplicity, not just additional
low-point coefficients. &
Constructed the explicit sum over allowed quartic boundary paths. \\
\addlinespace
Criticism / independent verification &
Test whether the general claim survives scrutiny and agrees with an independent
calculation. &
Clarified a technical point in the proof and checked eight- and ten-point coefficients
directly against the Born--Infeld action; a discrepancy was resolved by higher numerical
precision. \\
\bottomrule
\end{tabularx}
\caption{Complementary scientific responsibilities in the two-minus investigation}
\label{tab:two-minus-responsibilities}
\end{table}

What mattered was not only that these tasks were delegated, but that their outcomes were
brought into a single scientific assessment. A physical
explanation alone would not have supplied the requested formula; a formula fitting a few
points would not have established its validity; and agreement with finite numerical
tests could not replace a general argument. During the investigation, a technical
criticism of the duality proof was addressed, and an apparent eight-point disagreement
with an action-based check was traced to numerical cancellation rather than dismissed.
The branch lead integrated the formula, general derivation, and repaired checks into a
submission that could be assessed as an answer to the original question. The record does
not establish whether the formula or symmetry argument was conceived first, and it does
not isolate the causal effect of the researcher's earlier instruction on the team's
division of work.

The most consequential observation of the experiment was not simply the all-multiplicity
formula, but that the AI team brought the different demands of a scientific
investigation together into a coherent result. The formula, physical mechanism, general
argument, criticism, and independent checks were not separate deliverables left for the
researcher to reconcile. The branch lead integrated them into an assessable scientific
conclusion. For the researcher, this was the first compelling demonstration within the
experiment that an AI research team could close a substantial scientific loop.

Section~\ref{sec:bi} presents the formula, the duality mechanism that gives its
all-multiplicity proof, and the independent action checks.

\section{Born--Infeld: an all-multiplicity result and its mechanism}
\label{sec:bi}

The Born--Infeld action contains photon interactions of arbitrarily high order,
yet its flat-space tree amplitudes can be constructed recursively from their
behavior in special soft limits~\cite{Cheung2018Vector}. In four dimensions
these amplitudes also obey a simple helicity selection rule. A nonzero
amplitude requires equal numbers of positive- and negative-helicity
photons~\cite{RoslySelivanov2002}. The late-time wavefunction
of Born--Infeld electrodynamics in four-dimensional de Sitter space had not
previously been studied.

We began by computing the four- and six-photon wavefunction coefficients.
At four points, only the two-plus, two-minus configuration survives, just as
in flat space. At six points the all-plus and all-minus coefficients still
vanish, but the coefficient with four positive and two negative helicities
is nonzero even though the corresponding scattering amplitude vanishes. The
surprisingly simple form of this coefficient led us to ask whether the two-minus wavefunction
admits an explicit expression at every even multiplicity.

On the fixed de Sitter background of \cref{eq:metric}, the minimally coupled
Abelian Born--Infeld action~\cite{BornInfeld1934} is
\begin{equation}
 S_{\rm BI}=\Lambda^4\int d^4x\sqrt{-g}\left[
 1-\sqrt{1+\frac{F_{\mu\nu}F^{\mu\nu}}{2\Lambda^4}
 -\frac{(F_{\mu\nu}\widetilde F^{\mu\nu})^2}{16\Lambda^8}}
 \right],\qquad F=dA.
 \label{eq:bi-action}
\end{equation}
Indices in the action are raised with $g^{\mu\nu}$, and
$\widetilde F^{\mu\nu}=\epsilon^{\mu\nu\rho\sigma}F_{\rho\sigma}/(2\sqrt{-g})$
with $\epsilon^{0123}=+1$. We include no additional curvature or boundary
interactions. The boundary profile in \cref{eq:wavefunction} is the late-time
transverse gauge potential $\bA_i(\bk)$ in the coordinate basis, with
$k^i\bA_i(\bk)=0$. In four dimensions the scale factor cancels from the
Maxwell term. The linear solution in conformal time with this boundary value
and the Bunch--Davies prescription is
$A_i^{(1)}(\eta,\bk)=e^{ik\eta}\bA_i(\bk)$, where $k=|\bk|$.
The nonlinear Born--Infeld vertices retain their dependence on the de Sitter
scale factor. The symmetry $A\mapsto-A$ restricts the tree-level
wavefunction expansion to even multiplicity.

\subsection{The two-minus wavefunction at arbitrary multiplicity}

Expanding the Born--Infeld action \eqref{eq:bi-action} to fourth order in
$F$ gives the interaction density
\begin{equation}
 L_4=\frac{\sqrt{-g}}{32\Lambda^4}
 \left[(F_{\mu\nu}F^{\mu\nu})^2
       +(F_{\mu\nu}\widetilde F^{\mu\nu})^2\right].
 \label{eq:bi-quartic}
\end{equation}
Writing the contractions with the conformal Minkowski metric leaves the
factor $a^{-4}/\Lambda^4=\gamma\eta^4$, where $\gamma=H^4/\Lambda^4$.
For a photon with $q_{a\mu}=(k_a,\bk_a)$ and transverse polarization
$e_{a\mu}=(0,\boldsymbol\varepsilon_a)$, let
$f_{a\mu\nu}=q_{a\mu}e_{a\nu}-q_{a\nu}e_{a\mu}$.
For photons $a,b$, the two invariants in \cref{eq:bi-quartic} give
\begin{subequations}\label{eq:bi-four-polarization}
\begin{equation}
 \begin{aligned}
 P_{ab}&=f_{a\mu\nu}f_b^{\mu\nu}
   =2\big[(q_a\cdot q_b)(e_a\cdot e_b)-(q_a\cdot e_b)(q_b\cdot e_a)\big],\\
 Q_{ab}&=f_{a\mu\nu}\widetilde f_b^{\mu\nu}
   =2\epsilon^{\mu\nu\rho\sigma}q_{a\mu}e_{a\nu}q_{b\rho}e_{b\sigma}.
 \end{aligned}
 \label{eq:bi-polarization-invariants}
\end{equation}
For total energy $E=\sum_{a=1}^4 k_a$, the four-photon coefficient is
\begin{equation}
 \psi_4(\boldsymbol\varepsilon_1,\ldots,\boldsymbol\varepsilon_4)
 =-\frac{6\gamma}{E^5}
 \sum_{(ab|cd)}
 \bigl(P_{ab}P_{cd}+Q_{ab}Q_{cd}\bigr),
 \qquad ab|cd\in\{12|34,\,13|24,\,14|23\}.
 \label{eq:bi-four-pairings}
\end{equation}
\end{subequations}

To see which helicities contribute, set $X=\partial_z A-\nabla A_z$ and
$B=\nabla\times A$ in Euclidean time $z$. The quartic vertex factorizes as
\begin{equation}
 L_{4,E}=-\frac{\gamma z^4}{8}
 \bigl[(X^2+B^2)^2-4(X\cdot B)^2\bigr]
 =-\frac{\gamma z^4}{8}(X+B)^2(X-B)^2 .
 \label{eq:bi-quartic-chiral}
\end{equation}
On a free mode $X=-k\xi^h$ and $B=-hk\xi^h$ (\cref{app:bi-conventions}),
so $X+B$ selects positive helicity and $X-B$ selects negative helicity.
The vertex therefore takes two photons of each helicity. For external
legs $a^+,b^+,i^-,j^-$, only the pairing $ab|ij$ survives, and its
$P$ and $Q$ terms are equal. We follow the spinor-helicity conventions
of~\cite{Baumann2021Spinning}, with $\ang{a}{\bar a}=-2k_a$. The result is
\begin{equation}
 \psi_4^{a^+,b^+,i^-,j^-}
 =-\frac{12\gamma}{E^5}P_{ab}P_{ij}
 =-\frac{3\gamma\ang{\bar a}{\bar b}^2\ang{i}{j}^2}{E^5}.
 \label{eq:bi-seed}
\end{equation}

\begin{figure}[H]
\centering
\usetikzlibrary{decorations.pathmorphing}
\begin{tikzpicture}[font=\small,
 photon/.style={semithick,decorate,decoration={snake,amplitude=.65pt,
   segment length=4.2pt,pre length=1pt,post length=1pt}},
 interaction/.style={circle,fill,inner sep=1.8pt}]
 \begin{scope}
  \foreach \angle/\leg/\side in
   {180/i^-/east,125/a^+/south east,-125/b^+/north east,
    0/j^-/west,55/c^+/south west,-55/d^+/north west}{
   \draw[photon] (0,0)--(\angle:1.08);
   \node[anchor=\side,inner sep=1pt] at (\angle:1.08) {$\leg$};
  }
  \node[interaction] at (0,0) {};
  \node at (0,-1.52) {Sextic contact};
 \end{scope}
 \begin{scope}[xshift=6.4cm]
  \coordinate (leftv) at (-.8,0);
  \coordinate (rightv) at (.8,0);
  \foreach \v/\angle/\leg/\side in
   {leftv/180/i^-/east,leftv/125/a^+/south east,leftv/-125/b^+/north east,
    rightv/0/j^-/west,rightv/55/c^+/south west,rightv/-55/d^+/north west}{
   \draw[photon] (\v)--++(\angle:1.08)
      node[anchor=\side,inner sep=1pt] {$\leg$};
  }
  \draw[photon] (leftv)--(rightv);
  \node[above=2pt] at (0,0) {$p$};
  \node[interaction] at (leftv) {};
  \node[interaction] at (rightv) {};
  \node at (0,-1.52) {Quartic exchange};
 \end{scope}
\end{tikzpicture}
\caption{Bulk diagrams for the six-photon Born--Infeld wavefunction.
The exchange diagram shows the channel $(i,a,b)\,|\,(j,c,d)$.}
\label{fig:bi-six-bulk}
\end{figure}
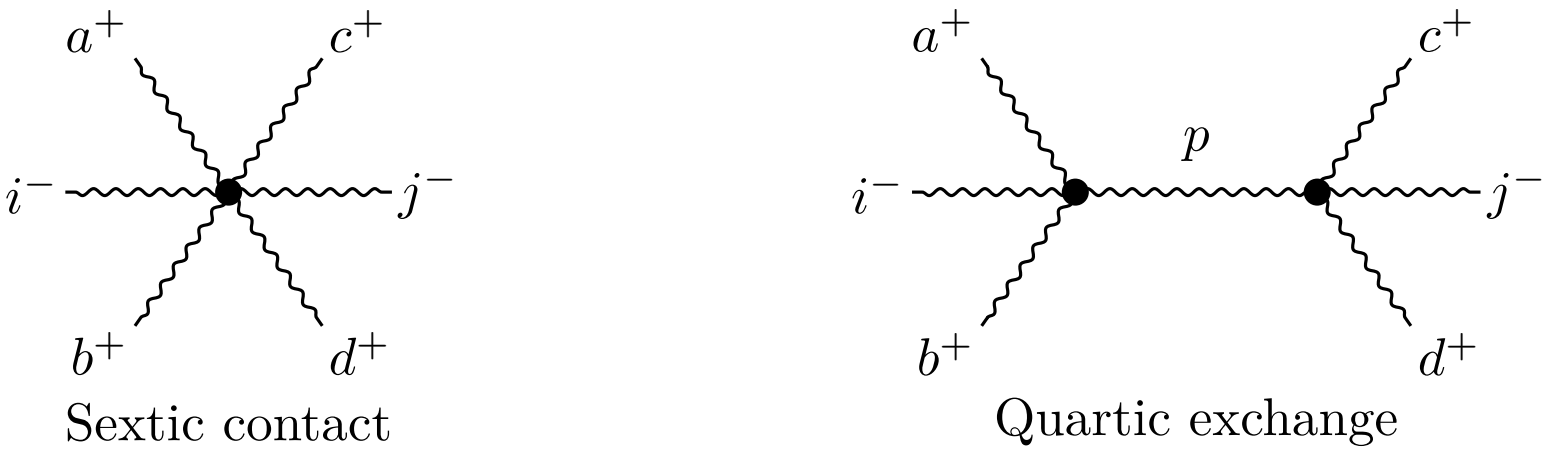

At six points, two bulk tree topologies contribute at order $\Lambda^{-8}$
(\cref{fig:bi-six-bulk}). The next term in the expansion of
\cref{eq:bi-action} gives the sextic contact vertex
\[
 L_6=-\frac{F_{\mu\nu}F^{\mu\nu}}{4\Lambda^4}\,L_4 ,
\]
with the metric contractions of \cref{eq:bi-quartic}. The exchange
diagram joins two quartic vertices by an internal photon line.

For four positive and two negative helicities, the sextic contact
contribution cancels the part of the exchange proportional to
$\delta(z-w)$, where $z,w$ are the two vertex times. The instantaneous
term required by Gauss's law supplies the longitudinal part of this
local exchange. What survives is the image term of the Dirichlet
propagator. Its time dependence is $e^{-p(z+w)}$, where $p$ is the
internal momentum magnitude. The two time integrals
therefore factorize, giving one fifth-order energy denominator per vertex.

Let $P$ contain the four positive-helicity labels. Each surviving channel
pairs two of them, $\{a,b\}$, with $i^-$ and the other two, $\{c,d\}$,
with $j^-$. Let $K,\bar K$ denote the spinors of the internal momentum
$\bK=\bk_i+\bk_a+\bk_b$, with $p=|\bK|$ and $\ang{K}{\bar K}=-2p$.
The six choices give
\begin{equation}
 \psi_6^{P+;i-,j-}=-9\gamma^2
 \sum_{\{a,b\}\subset P}
 \frac{1}{p}\,
 \frac{\ang{\bar a}{\bar b}^2\ang{i}{\bar K}^2}{(k_i+k_a+k_b+p)^5}\,
 \frac{\ang{\bar c}{\bar d}^2\ang{j}{K}^2}{(k_j+k_c+k_d+p)^5}.
 \label{eq:bi-six}
\end{equation}
The coefficient is generically nonzero. It has no total-energy pole,
in accord with the vanishing flat-space amplitude in this helicity sector.

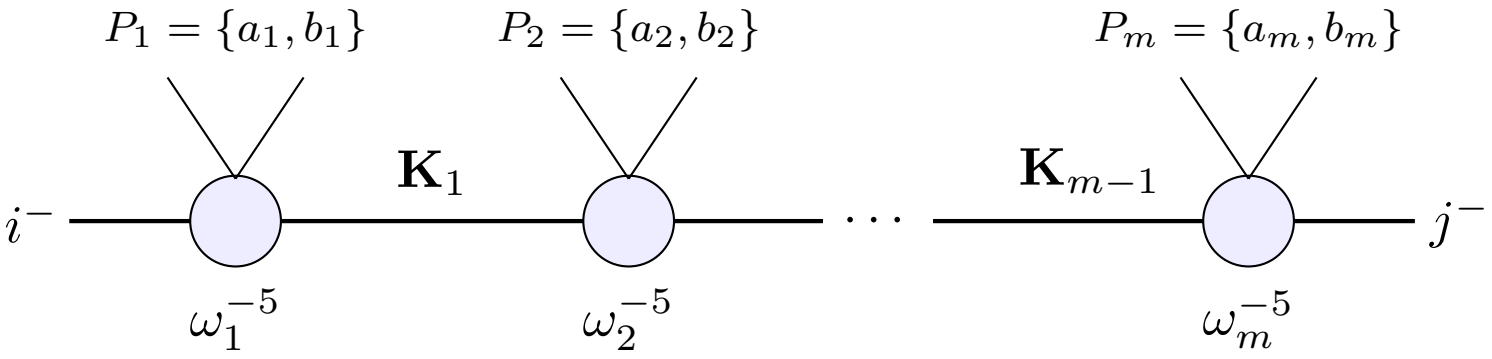
\begin{figure}[H]
\centering
\begin{tikzpicture}[x=1cm,y=1cm,font=\small,
 vertex/.style={circle,draw,fill=blue!7,minimum size=6mm,inner sep=0pt}]
 \draw[thick] (-1.1,0)--(7.8,0);
 \foreach \x/\lab in {0/1,2.6/2,6.7/m}{
   \node[vertex] at (\x,0) {};
   \draw (\x,0.28)--(\x-0.45,0.95);
   \draw (\x,0.28)--(\x+0.45,0.95);
   \node[font=\scriptsize] at (\x,1.26) {$P_{\lab}=\{a_{\lab},b_{\lab}\}$};
   \node at (\x,-0.65) {$\omega_{\lab}^{-5}$};
 }
 \node[fill=white] at (4.25,0) {$\cdots$};
 \node at (-1.35,0) {$i^-$};
 \node at (8.1,0) {$j^-$};
 \node at (1.3,0.32) {$\bK_1$};
 \node at (5.65,0.32) {$\bK_{m-1}$};
\end{tikzpicture}
\caption{A term in the Born--Infeld formula. The vertices are quartic
boundary kernels and the internal lines implement boundary sewing.
Each vertex carries a pair of plus labels $P_r$ and a factor $\omega_r^{-5}$.
An internal line of momentum $\bK_r$ carries a factor $1/p_r$.
Its spinor appears as $\bar K_r$ at the vertex to its left and $K_r$ at
the vertex to its right.}
\label{fig:bi-path}
\end{figure}

For $n=2m+2$ photons, $m\geq1$, let $P$ denote the set of all $2m$ plus labels.
Number the vertices in \cref{fig:bi-path} from $i^-$ to $j^-$.
Vertex $r$ carries the pair $P_r=\{a_r,b_r\}$ of plus labels.
The internal momentum $\bK_r$ after vertex $r$ and the energy
$\omega_r$ at that vertex are given by
\begin{align}
 \bK_r&=\bk_i+\sum_{s=1}^r(\bk_{a_s}+\bk_{b_s}),
 &p_r&=\sqrt{\bK_r^2} &&(1\leq r<m),\nonumber\\
 \omega_r&=k_{a_r}+k_{b_r}+p_{r-1}+p_r,
 &p_0&=k_i,\quad p_m=k_j &&(1\leq r\leq m).
 \label{eq:bi-path-data}
\end{align}

Each vertex supplies two squared brackets, one for its plus pair and one
for the two legs along the path. At eight points the numerator for one
ordering is
\[
 \underbrace{\ang{\bar a_1}{\bar b_1}^2\ang{i}{\bar K_1}^2}_{\text{left vertex}}\quad
 \underbrace{\ang{\bar a_2}{\bar b_2}^2\ang{K_1}{\bar K_2}^2}_{\text{middle vertex}}\quad
 \underbrace{\ang{\bar a_3}{\bar b_3}^2\ang{K_2}{j}^2}_{\text{right vertex}} .
\]
Each internal spinor phase cancels between adjacent vertices.
Taking $p_r>0$ for nonzero real channel momenta, the two-minus
wavefunction for $m\geq2$ is
\begin{equation}
 \boxed{\displaystyle
 \psi_{2m+2}^{P+;i-,j-}=-(3\gamma)^m
 \sum_{\mathrm{perms}}
 \left(\prod_{r=1}^m\frac{\ang{\bar a_r}{\bar b_r}^2}{\omega_r^5}\right)
 \frac{\ang{i}{\bar K_1}^2
 \left(\prod_{r=1}^{m-2}\ang{K_r}{\bar K_{r+1}}^2\right)
 \ang{K_{m-1}}{j}^2}
 {\prod_{r=1}^{m-1}p_r}.}
 \label{eq:bi-alln}
\end{equation}
The sum runs over permutations of the $2m$ positive-helicity labels in
the slots $(a_1,b_1),\ldots,(a_m,b_m)$, counting exchanges within each
pair only once. This gives $(2m)!/2^m$ distinct terms, including 6 at
six points and 90 at eight points.

At six points ($m=2$) the product of interior brackets is empty, giving
\cref{eq:bi-six}. At four points ($m=1$) the single vertex carries
$\ang{i}{j}^2$ in place of the entire internal-line fraction,
recovering \cref{eq:bi-seed}. All squares are ordinary complex squares.

In the bulk calculation, higher Born--Infeld contact vertices, transverse
exchanges, and longitudinal constraint terms all contribute. Their sum
takes the form \cref{eq:bi-alln}, in which every term is specified by the
external kinematics. This expresses the coefficient without any remaining
time integrals or lower-point wavefunctions to evaluate. For $n>4$ there
is no total-energy denominator.

\subsection{The two-minus formula from electromagnetic duality}

\Cref{eq:bi-alln} sums the contributions of infinitely many Born--Infeld
tree diagrams as the number of photons varies. At higher multiplicity,
new contact vertices enter and the exchange diagrams have increasingly
complicated topologies. Yet the two-minus wavefunction retains a remarkably
simple form. Each term is built from the same four-photon coefficient,
repeated along a chain with a factor $1/p$ for each joining line. What
enforces this factorization at every multiplicity?

The answer comes from electromagnetic duality. In source-free Born--Infeld
theory, a rotation of the magnetic field $B$ and the electric displacement
$D=\partial L/\partial E$ maps a solution of the field equations to another
solution~\cite{DeserTeitelboim1976,GibbonsRasheed1995},
\[
 \begin{pmatrix} B\\ D\end{pmatrix}
 \longrightarrow
 \begin{pmatrix}\cos\theta&\sin\theta\\-\sin\theta&\cos\theta\end{pmatrix}
 \begin{pmatrix} B\\ D\end{pmatrix}.
\]
In Maxwell theory $D=E$, so a quarter-turn exchanges the electric and
magnetic fields up to a sign. The Born--Infeld interaction makes $D$ a
nonlinear function of the fields, but the rotation remains an exact symmetry.

What does this rotation imply for the connected coefficients $\psi_n$?
Consider a real, unit-normalized transverse mode of helicity $h=\pm1$
and momentum magnitude $k$. Its magnetic field is $B_h=-hk\bA_h$,
so the infinitesimal rotation gives
\[
 \delta\bA_h=-\frac{h}{k}D_h\,\delta\theta,
 \qquad \delta D_h=hk\bA_h\,\delta\theta .
\]
The displacement $D_h$ is the momentum conjugate to $\bA_h$. The two
variations thus fix the derivatives of the generator $G_h$. Integrating
them gives
\[
 \frac{\partial G_h}{\partial D_h}=-\frac{h}{k}D_h,\qquad
 \frac{\partial G_h}{\partial\bA_h}=-hk\bA_h
 \qquad\Longrightarrow\qquad
 G_h=-\frac{h}{2k}\bigl(D_h^2+k^2\bA_h^2\bigr).
\]
At each conformal time the Born--Infeld Hamiltonian depends on $B$ and
$D$ only through $B^2+D^2$ and $(B\times D)^2$. Both are invariant under
the rotation, and its generator $G=\sum_{k,h}G_h$ has no explicit time
dependence. Thus $G$ is conserved even as the scale factor evolves.
On the regular Bunch--Davies solution the fields decay at the tilted
past endpoint, so $G=0$ there and hence at the final boundary.

Separate the free Gaussian from the interacting coefficients in
\cref{eq:wavefunction},
\[
 \Psi_{\rm BD}[\bA]\propto
 \exp\!\left[-\frac12\sum_{k,h}k\bA_h^2-W[\bA]\right],
\]
where $W$ contains $\psi_4,\psi_6,\ldots$. Varying the final field in
the classical action gives its conjugate momentum. Since
$\Psi_{\rm BD}\propto e^{iS_{\rm cl}}$ at tree level,
\[
 D_h=\frac{\partial S_{\rm cl}}{\partial\bA_h}
 =-i\,\frac{\partial\log\Psi_{\rm BD}}{\partial\bA_h}
 =i\left(k\bA_h+\frac{\partial W}{\partial\bA_h}\right).
\]
To evaluate the symmetry condition $\widehat G\Psi_{\rm BD}=0$ at tree
level, we substitute this momentum into $G=0$. The free terms cancel,
leaving
\begin{equation}
 \begin{aligned}
 0&=\sum_{k,h}\frac{h}{2k}
 \left[\left(k\bA_h+\frac{\partial W}{\partial\bA_h}\right)^2
       -k^2\bA_h^2\right] \\
 &\Longrightarrow\quad
 \sum_{k,h}h\bA_h\frac{\partial W}{\partial\bA_h}
 =-\frac12\sum_{k,h}\frac{h}{k}
       \left(\frac{\partial W}{\partial\bA_h}\right)^2 .
 \end{aligned}
 \tag{W}\label{eq:bi-ward-W}
\end{equation}

On the left of \eqref{eq:bi-ward-W}, $\bA_h\,\partial/\partial\bA_h$
counts legs of helicity $h$. Summing with weight $h$ gives
$(n_+-n_-)\psi_n$ for an $n$-photon coefficient. On the right, each
derivative removes one boundary field from a connected coefficient.

\begin{samepage}
For example, let
$\bK=\bk_1+\bk_2+\bk_3$. Differentiating the quartic term with legs
$(1,2,3,(-\bK)^h)$ with respect to its last mode leaves
$\psi_4(1,2,3,(-\bK)^h)\bA_1\bA_2\bA_3$.
The opposite-momentum derivative on the term with legs $(4,5,6,\bK^h)$
likewise leaves three fields. Their product contributes
$\psi_4(1,2,3,(-\bK)^h)\psi_4(4,5,6,\bK^h)$ to the six-photon term.\par
\end{samepage}

At general even $n\geq4$, the product sums over unordered splits $L|R$,
with an odd number of external photons on each side, at least three.
Write $\psi_L^h,\psi_R^h$ for the two coefficients. The superscript
labels the additional leg, of momentum $-\bK$ on the left and $\bK$
on the right, where $\bK=\sum_{a\in L}\bk_a$ and $p=|\bK|$.
In our polarization convention equal helicities at opposite momenta
pair to $1/2$ and opposite helicities pair to zero, so the inverse
pairing supplies a factor of two
(\cref{app:bi-conventions}). The two orders of each split cancel the
$1/2$ in \eqref{eq:bi-ward-W}. Equating the coefficients of the same
$n$ external modes on both sides of \eqref{eq:bi-ward-W} now gives
\begin{equation}
 \boxed{\displaystyle
 (n_+-n_-)\,\psi_n
 =\sum_{L|R}\frac{2}{p}
   \left(\psi_L^-\psi_R^- - \psi_L^+\psi_R^+\right).}
 \label{eq:bi-Ward-full}
\end{equation}
For balanced helicities the left-hand side vanishes. In particular,
the balanced four-point seed is supplied by \cref{eq:bi-seed}.

Now take two external minus photons. The quartic seed requires two minus
legs, and \cref{eq:bi-Ward-full} extends this minimum to every interacting
coefficient by induction. With at most one external minus, even a minus
at each end of the join leaves one lower-point factor with fewer than two,
while $n_+-n_-$ is nonzero. With exactly two external minuses, each factor
must receive one of them and the joining line must supply its second
minus. Both factors are therefore two-minus coefficients. For $2m$
external plus photons, $n_+-n_-=2(m-1)$, so \cref{eq:bi-Ward-full} gives
\begin{equation}
 \boxed{\displaystyle
 (m-1)\,\psi_{2m+2}^{(2-)}
 =\sum_{\substack{L|R\\ i\in L,\,j\in R}} \psi_L^{(2-)}\,\frac{1}{p}\,\psi_R^{(2-)} ,
 \qquad m\geq2 .}
 \label{eq:bi-sewing}
\end{equation}
Here $i,j$ label the two external minus photons. At six points the six
choices of the plus pair accompanying $i^-$ give \cref{eq:bi-six}.
At eight points the recursion joins a four-point and a six-point
coefficient. We checked \cref{eq:bi-alln} numerically against a direct
calculation from the Born--Infeld action for 19 eight-point and five
ten-point configurations.

We can now solve the recursion \eqref{eq:bi-sewing} starting from the
four-photon seed \eqref{eq:bi-seed}. Iterating it gives a chain of $m$
quartic vertices between $i^-$ and $j^-$, with one pair of plus photons
at each vertex and a factor $1/p$ on each internal line. Any of the
$m-1$ links can be the split in the last recursion step, so the
right-hand side counts each chain $m-1$ times. Dividing by the prefactor
in \cref{eq:bi-sewing} leaves each chain once. Inserting the seed
\eqref{eq:bi-seed} at each vertex and summing over all pairings of the
plus photons and their order along the chain gives the closed formula~\eqref{eq:bi-alln}.

\section[BCFW: communicating scientific understanding and exercising judgment]%
{BCFW: communicating scientific understanding\\and exercising judgment}
\label{sec:bcfw}

\subsection{The BCFW Investigation}

The BCFW investigation began with a scientific direction that had already emerged
through extensive discussions between the researcher and ChatGPT Pro. The researcher
had identified a reduced wavefunction coefficient, denoted by \(R\),\footnote{Here
\(R\) is the cut-subtracted remainder of the color-ordered tree-level Yang--Mills
wavefunction in four-dimensional de Sitter space.} whose meromorphic structure made
reconstruction from residues a promising possibility. Yet knowing that an object might
be reconstructible did not determine how to obtain a useful recursion. Earlier
investigations had explored different deformations, produced low-point results, and
undertaken substantial calculations and independent checks, including, in the
researcher's account, multi-agent work with criticism and adversarial scrutiny. These
efforts advanced the investigation but did not produce a construction that the
researcher regarded as a satisfactory basis for further development. What remained
unresolved was not simply how to reconstruct \(R\), but how to find a recursive
organization that revealed the kind of simplicity the researcher sought.

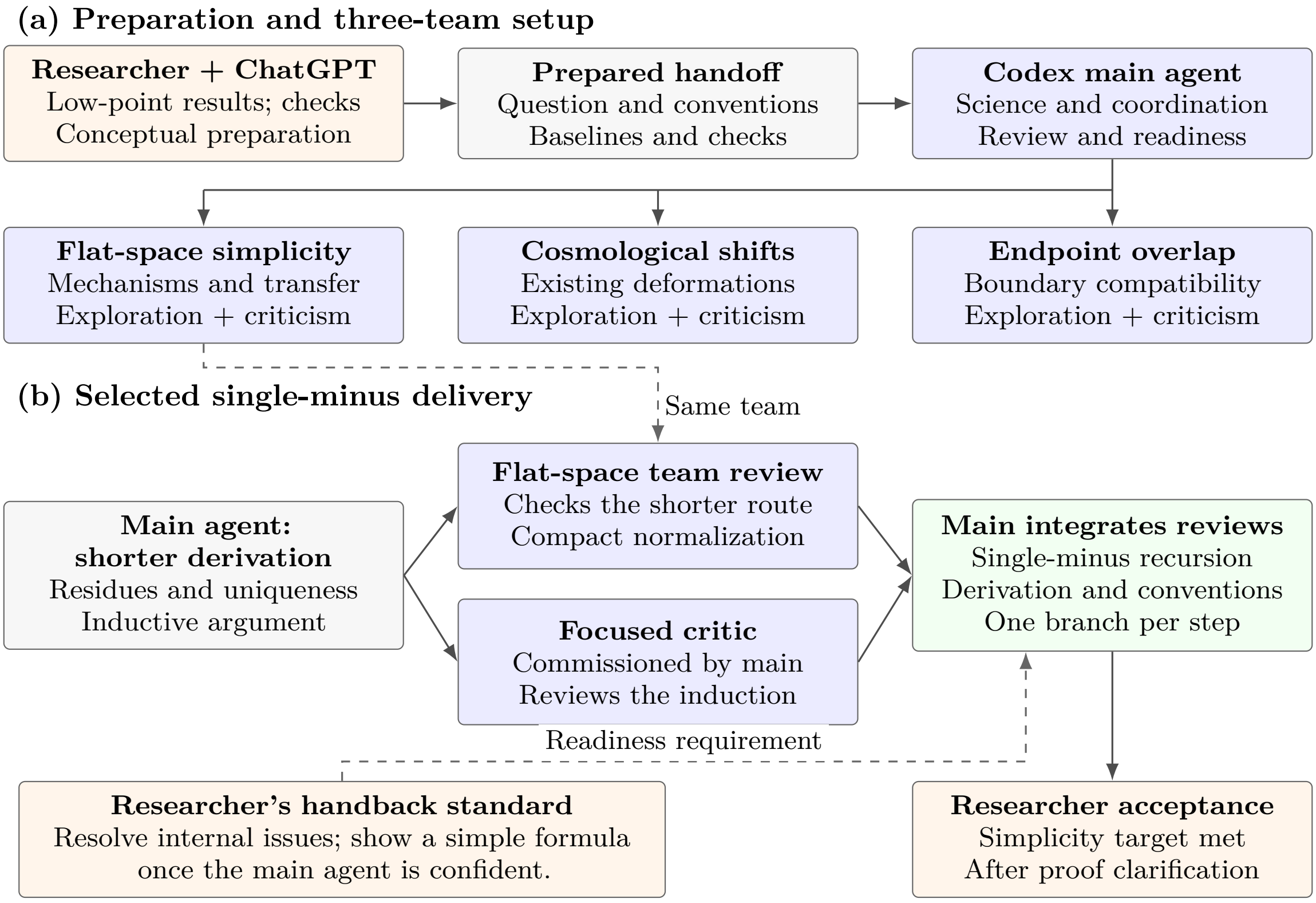
\begin{figure}[H]
\centering
\begin{tikzpicture}[x=1cm,y=1cm,font=\fontsize{9}{10.5}\selectfont,
 box/.style={draw=black!60,rounded corners=2pt,align=center,
   inner sep=4.5pt,minimum height=1.2cm},
 human/.style={box,fill=orange!8},
 agent/.style={box,fill=blue!8},
 work/.style={box,fill=black!3},
 evidence/.style={box,fill=green!5},
 flow/.style={-{Latex[length=2mm]},line width=0.6pt,draw=black!70},
 continuation/.style={flow,dashed,draw=black!60},
 note/.style={font=\fontsize{9}{10.5}\selectfont,align=center,
   fill=white,inner sep=2pt}]

 \node[anchor=west,font=\fontsize{10}{11.5}\selectfont\bfseries]
   at (0.1,1.05) {(a) Preparation and three-team setup};
 \node[human,text width=4.3cm] (preparation) at (2.4,0.1)
   {\textbf{Researcher + ChatGPT}\\
    Low-point results; checks\\Conceptual preparation};
 \node[work,text width=4.3cm] (handoff) at (7.65,0.1)
   {\textbf{Prepared handoff}\\
    Question and conventions\\Baselines and checks};
 \node[agent,text width=4.3cm] (main) at (12.9,0.1)
   {\textbf{Codex main agent}\\
    Science and coordination\\Review and readiness};
 \draw[flow] (preparation.east)--(handoff.west);
 \draw[flow] (handoff.east)--(main.west);

 \node[agent,text width=4.3cm] (flatteam) at (2.4,-2.0)
   {\textbf{Flat-space simplicity}\\
    Mechanisms and transfer\\Exploration + criticism};
 \node[agent,text width=4.3cm] (shiftteam) at (7.65,-2.0)
   {\textbf{Cosmological shifts}\\
    Existing deformations\\Exploration + criticism};
 \node[agent,text width=4.3cm] (overlapteam) at (12.9,-2.0)
   {\textbf{Endpoint overlap}\\
    Boundary compatibility\\Exploration + criticism};
 \draw[black!70,line width=0.6pt] (main.south)--(12.9,-0.9)--(2.4,-0.9);
 \draw[flow] (2.4,-0.9)--(flatteam.north);
 \draw[flow] (7.65,-0.9)--(shiftteam.north);
 \draw[flow] (12.9,-0.9)--(overlapteam.north);

 \node[anchor=west,font=\fontsize{10}{11.5}\selectfont\bfseries]
   at (0.1,-3.3) {(b) Selected single-minus delivery};
 \node[work,text width=4.3cm,minimum height=1.6cm]
   (derivation) at (2.4,-5.35)
   {\textbf{Main agent:}\\\textbf{shorter derivation}\\
    Residues and uniqueness\\Inductive argument};
 \node[agent,text width=4.3cm,minimum height=1.45cm]
   (assessment) at (7.65,-4.55)
   {\textbf{Flat-space team review}\\
    Checks the shorter route\\Compact normalization};
 \node[agent,text width=4.3cm,minimum height=1.45cm]
   (critic) at (7.65,-6.35)
   {\textbf{Focused critic}\\
    Commissioned by main\\Reviews the induction};
 \node[evidence,text width=4.3cm,minimum height=1.75cm]
   (integrated) at (12.9,-5.35)
   {\textbf{Main integrates reviews}\\
    Single-minus recursion\\Derivation and conventions\\One branch per step};

 \draw[continuation] (flatteam.south)--(2.4,-2.95)--(7.65,-2.95)
   --node[note,right,pos=0.5]{Same team}(assessment.north);
 \draw[flow] (derivation.east)--(assessment.west);
 \draw[flow] (derivation.east)--(critic.west);
 \draw[flow] (assessment.east)--(integrated.west);
 \draw[flow] (critic.east)--(integrated.west);

 \node[human,text width=7.15cm,minimum height=1.15cm]
   (standard) at (4.0,-8.4)
   {\textbf{Researcher's handback standard}\\
    Resolve internal issues; show a simple formula\\
    once the main agent is confident.};
 \node[human,text width=4.3cm,minimum height=1.3cm]
   (acceptance) at (12.9,-8.4)
   {\textbf{Researcher acceptance}\\
    Simplicity target met\\After proof clarification};
 \draw[flow] (integrated.south)--(acceptance.north);
 \draw[continuation] (standard.north)--(4.0,-7.5)
   --node[note,above]{Readiness requirement}(11.9,-7.5)
   --([xshift=-1cm]integrated.south);
\end{tikzpicture}
\caption{The BCFW investigation, 11--12 November 2026. Panel (a) shows
the preparation and the three teams organized by the Main Agent. Panel (b)
follows its single-minus derivation through branch and critic review to the
researcher's acceptance. The inherited closed product served as a candidate
in the derivation. The resulting recursion uses a four-point seed and a
lower-point remainder at each step.}
\label{fig:bcfw-implementation}
\end{figure}

The subsequent Codex investigation inherited this scientific understanding together
with the earlier calculations, conventions, code, and unresolved questions. Its
organization gave the outer Main Agent a broader role than coordinating parallel
calculations: it was expected to assess scientific progress, direct further
investigations, and decide when results were ready for the researcher
(\cref{fig:bcfw-implementation}). These responsibilities were not fully realized
simply by specifying them. Early in the investigation, the researcher had to clarify
that unresolved discrepancies should be investigated within the AI team rather than
passed upward as unfinished reports. The Main Agent responded by returning the
relevant work for further diagnosis. Thus, the change was not the introduction of
multi-agent research or independent criticism, both of which had already been used,
but an attempt to make continuing scientific assessment and responsibility part of the
research organization itself.

\subsection{Communicating Scientific Understanding}

The scientific objective was more demanding than establishing constructibility. A
function may be reconstructible from its residues without yielding a particularly
useful recursion: different deformations can expose many contributions, each requiring
additional lower-point information. Part of the remarkable simplicity of the original
BCFW construction is illustrated by the MHV scattering amplitudes, for which an
appropriate deformation leaves only a single contributing recursive diagram at each
multiplicity~\cite{Britto2005Recursion}. The importance of this result lies not merely
in using on-shell data, but in revealing a much simpler organization of that data. The
researcher sought an analogous organizing principle for cosmological wavefunctions.
This distinction between obtaining a valid construction and finding a scientifically
meaningful one became central to the discussions with the AI research system.

The researcher sought to communicate this scientific objective through discussion
rather than by prescribing a particular deformation or a numerical measure of
simplicity. The dialogue returned to three related questions: what made the original
BCFW construction scientifically significant, why a mathematically valid on-shell
reconstruction might still fall short of that achievement, and why reducing the number
of terms did not necessarily constitute a meaningful simplification. These
distinctions mattered when assessing concrete proposals. A representation with fewer
displayed contributions could still conceal complexity in its weights, Jacobians, or
lower-point ingredients. When the Main Agent began to turn simplicity into fixed
criteria, the researcher challenged that assessment and asked it to reconsider what
the construction actually revealed. The purpose of the dialogue was not to supply a
solution, but to establish the scientific considerations by which possible solutions
should be judged.

\subsection{Scientific Judgment in Action}

The significance of these discussions became visible in the Main Agent's subsequent
research decisions (\cref{tab:judgment-actions}). When the researcher questioned
whether an existing construction was genuinely simple, the Main Agent did not merely
attempt further algebraic simplification. It reconsidered the criteria by which
different constructions should be compared and organized new investigations of their
analytic structure, alternative deformations, and possible reorganizations of their
contributions. These investigations did not all produce improvements. In one case, a
deformation that avoided an awkward weight required more recursive terms; in another,
an initially unpromising approach led the Main Agent to reformulate the task around
reconstructing an entire lower-point discontinuity rather than its separate
components. The important observation was not that every choice succeeded, but that
the Main Agent used the scientific objective to reassess intermediate results and
formulate further research questions.

The Main Agent's role extended beyond assessing results and redirecting other teams.
During the single-minus investigation, a central challenge was to justify the general
result without assuming the desired large-deformation behavior. Rather than simply
delegating this difficulty, the Main Agent proposed its own proof strategy: match the
residues of the candidate expression at all relevant poles, then use its analytic
structure and helicity weights to establish uniqueness. It developed the residue
argument itself and submitted the derivation for scrutiny. A research branch checked
the algebra and normalization, while a separate critic examined the analytic
assumptions and the uniqueness argument. The Main Agent then reviewed these
assessments and integrated the checked reasoning into the final result. This episode
illustrates a role beyond research coordination: the Main Agent formulated a
mathematical strategy, contributed directly to its development, organized critical
examination of its own argument, and assumed responsibility for integrating the result
into the scientific investigation.

\begin{table}[H]
\centering
\small
\setlength{\tabcolsep}{5pt}
\renewcommand{\arraystretch}{1.12}
\begin{tabularx}{\textwidth}{@{}>{\raggedright\arraybackslash}p{0.23\textwidth}YY@{}}
\toprule
Scientific concern & Actual research action & Observed consequence \\
\midrule
What makes the recursion physically intelligible and simple? &
The Main Agent tasked the flat-space team with explaining the simplicity
mechanism, distinguishing physical requirements from representation
choices, and justifying the remainder's analytic structure. &
The team identified the allowed pole structure as the unresolved proof
issue and distinguished energy normalization from the required channel
Jacobian. \\
\addlinespace
Could a different deformation improve the checked MHV representation? &
The Main Agent commissioned an energy-preserving shift comparison, then
proposed combining the original channel Jacobian with the explicit
cubic factor and requested independent checking. &
The alternative removed the energy weight but needed more MHV residues.
The separate cubic/Jacobian simplification was checked and retained in
the two-term construction. \\
\addlinespace
Does genuine lower-point reconstruction improve the organization? &
The Main Agent excluded reuse of a known off-shell numerator. When the joint
endpoint construction remained longer, it assigned reconstruction of
the whole lower-point discontinuity as a unit, rather than expanding
its pieces separately, and later proposed a candidate. &
The endpoint team reported a shorter five-point MHV reconstruction,
which the Main Agent included in the delivery. This was a separate finite-point MHV result. \\
\addlinespace
Can a simpler derivation justify the scoped result? &
The Main Agent developed an all-residue and uniqueness induction, sent it to
the flat-space team for assessment, and commissioned focused criticism
of the proof and its physical inputs. &
The Main Agent incorporated the positive review and the team's checked
normalization, then delivered the one-branch recursion and its
inductive argument within the agreed scope. \\
\addlinespace
Does the delivery meet the motivating simplicity target? &
The Main Agent presented the one-branch recursion. The researcher requested
four- and five-point examples and clarification of the longer proof. &
The researcher accepted the single-minus result after the Main Agent clarified that the large-\(z\) bound followed from the residue and uniqueness argument. \\
\bottomrule
\end{tabularx}
\caption{How the Main Agent turned the simplicity objective into team assignments,
compared their outcomes, and selected the single-minus recursion for review.}
\label{tab:judgment-actions}
\end{table}

\subsection{A Meaningful Scientific Delivery}

The most striking outcome of the single-minus investigation was not simply that the AI
system obtained a compact recursion, but how that result was delivered. The researcher
had explained the kind of scientific simplicity being sought, without prescribing the
deformation or the form of the final answer. The Main Agent then pursued and assessed
different constructions, developed a general argument, and organized its review.
Rather than returning a collection of candidate expressions for the researcher to
evaluate, it selected and presented a result that it judged to meet the scientific
objective. For the normalized reduced wavefunction coefficient \(\mathscr
R_n=(\prod_{j=2}^{n}k_j)R_n\), the delivered recursion was
\[
\mathscr R_n(1^-,2^+,\ldots,n^+)
=-\frac{\langle1\bar2\rangle}{4\langle12\rangle}
\mathscr R_{n-1}(J^-,\widehat3^+,4^+,\ldots,n^+),
\qquad n\ge5.
\]
Here \(J\) is the energy-flipped internal leg and \(\widehat 3\) denotes leg 3 at the
shifted pole. Starting from a four-point seed, this construction involves just one
recursive branch at each step and closes on the same single-minus family.
The derivation of this recursion and its implications for Yang--Mills
wavefunctions will be presented separately~\cite{MeiBCFWInPreparation}.

The significance of this delivery became clear in the researcher's response. The Main
Agent had presented not only the compact recursion but also a reviewed general
argument, making the basis of the result available for scientific assessment. The
researcher recognized the recursion as precisely the kind of construction sought
throughout the investigation and accepted the single-minus objective as achieved. What
was striking was that the researcher had not needed to guide the system through each
intermediate choice or select the final answer from competing proposals. This provided
a concrete example of scientific understanding communicated through human--AI dialogue
becoming effective in the research system's subsequent judgments and decisions.

\FloatBarrier
\section[Scientific Judgment, Research Responsibility, and the Human--AI Research Interface]%
{Scientific Judgment, Research Responsibility,\\and the Human--AI Research Interface}
\label{sec:research-interface}

\begin{figure}[p]
\centering
\begin{tikzpicture}[x=1cm,y=1cm,font=\fontsize{10}{12}\selectfont,
 box/.style={draw=black!55,rounded corners=3pt,align=center,inner sep=6pt},
 flow/.style={-{Latex[length=2mm]},line width=0.7pt,draw=black!70},
 feedback/.style={flow,dashed},
 note/.style={align=center,fill=white,inner sep=2pt,
   font=\fontsize{10}{12}\selectfont}]

 \node[align=center,font=\fontsize{10}{12}\selectfont\bfseries]
   at (7.8,1.65)
   {Human attention where it has greatest scientific influence (\ref{sec:human-attention})};

 \node[box,fill=orange!8,text width=12.8cm,minimum height=2.0cm]
   (dialogue) at (7.8,0)
   {\textbf{Scientific judgment (\ref{sec:judgment-analysis})}\\[3pt]
    Human researcher $\longleftrightarrow$ scientifically active Main Agent\\[3pt]
    Extensive, repeated dialogue develops and revises\\
    what counts as meaningful scientific progress};

 \node[box,fill=blue!7,text width=10.8cm,minimum height=2.0cm]
   (lead) at (7.8,-3.25)
   {\textbf{Scientific responsibility (\ref{sec:responsibility-analysis})}\\[3pt]
    \textbf{Main Agent as scientific lead}\\
    Its own understanding maintains purpose, assesses significance\\
    and guides decisions across substantial team research};
 \draw[flow] (dialogue.south)--node[note,left=2mm]
   {Developing scientific purpose}(lead.north);

 \node[box,fill=black!3,text width=6.1cm,minimum height=1.8cm]
   (research) at (4.45,-6.5)
   {\textbf{Extended investigation}\\[3pt]
    Teams explore, derive and check;\\
    criticize, repair and reassess};
 \node[box,fill=green!7,text width=5.1cm,minimum height=1.8cm]
   (result) at (11.75,-6.5)
   {\textbf{Scoped closure}\\[3pt]
    Meaningful, assessable result\\
    Understanding, argument\\
    and evidence};
 \draw[flow] (lead.south)--(7.8,-4.95)--(4.45,-4.95)--(research.north);
 \node[note] at (6.15,-4.7) {Scientific direction};
 \draw[flow] (research.east)--(result.west);

 \draw[feedback] (research.west)--(0.45,-6.5)|-(lead.west);
 \node[note,text width=2.65cm] at (1.95,-4.8)
   {Evidence and\\insufficiencies};
 \draw[feedback] (result.north)--node[note,right=2mm]
   {Assess\\delivery}(result.north |- lead.south);

 \draw[feedback,draw=orange!55!black]
   (lead.east)--(15.15,-3.25)|-(dialogue.east);
 \node[note,text width=4.6cm,anchor=east] at (15.05,-1.6)
   {Discoveries and difficulties\\reopen scientific dialogue};
 \node[align=center,text width=13.2cm] at (7.8,-8.4)
   {Renewed dialogue can reshape research objectives,\\
    stopping rules, review and scientific responsibility};
\end{tikzpicture}
\caption{Scientific judgment, responsibility and extended investigation.
Developing judgment from open-ended human--AI dialogue guides and
redirects substantial research through scientifically competent
leadership; greater agent count alone is not this capability.
Solid arrows carry purpose into research and scoped delivery. Dashed
feedback returns evidence, insufficient results and deliveries to
the main agent's assessment; the outer path brings discoveries,
difficulties and reconsidered purposes back into human--AI dialogue,
which can also reshape research practice. Human attention is directed
where it has greatest scientific influence, with extensive dialogue
and no fixed division between ideas and calculation. This is a
conceptual map of the documented collaboration, not a set of decision
rules or a measured causal or architectural comparison.}
\label{fig:research-interface}
\end{figure}
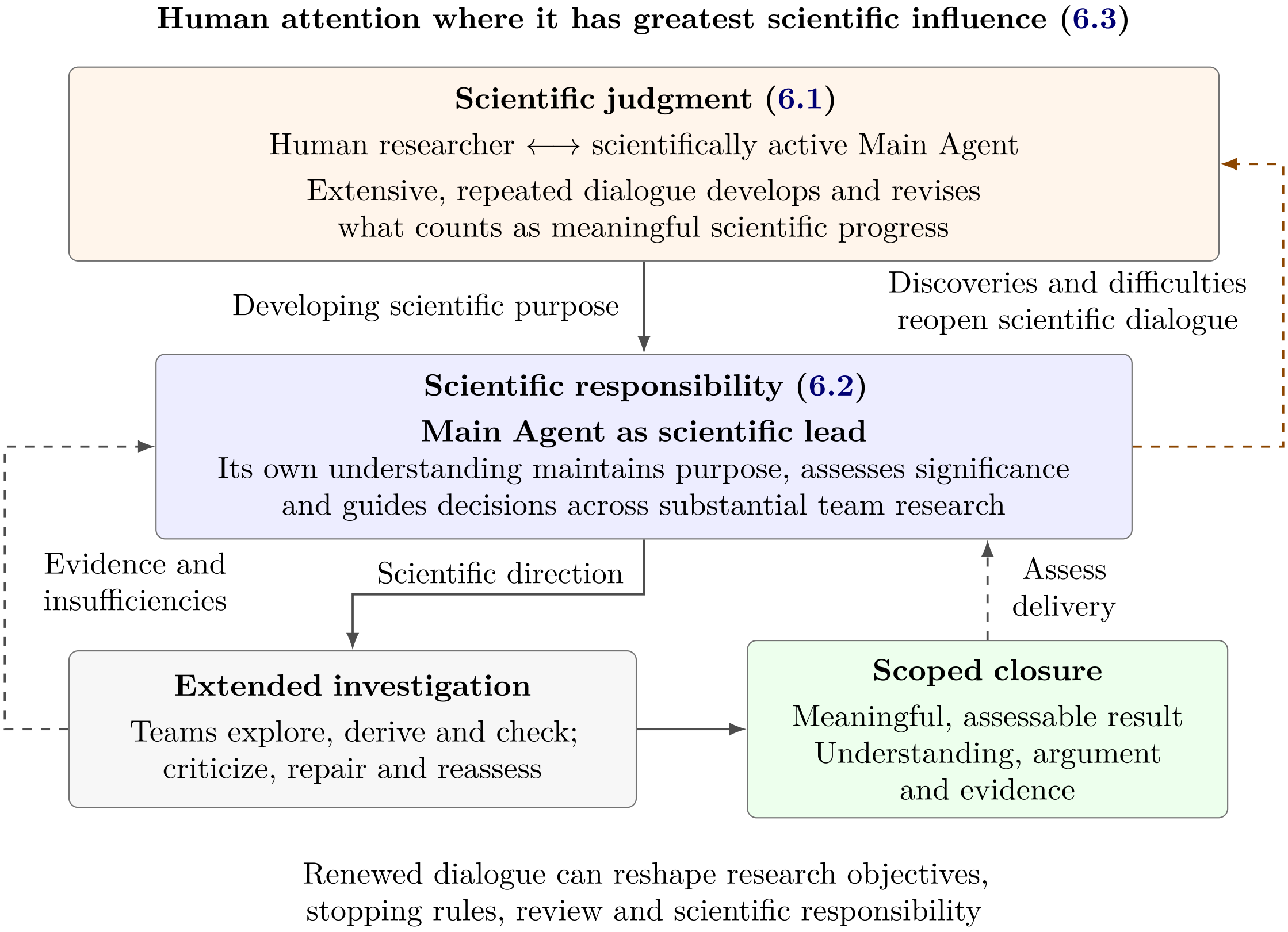

\emph{The capability realized in these cases is carrying developing
scientific judgment through an extended investigation, so that it
governs what the AI investigates, rejects, repairs and delivers.}
Multiple agents and validated subtasks can produce substantial local
progress while leaving the intended scientific advance unmet. The
additional capability lies in keeping the scientific purpose operative as the
work expands. A scientifically active main agent does this by assessing
the significance of candidate results, formulating the next research
question, contributing mathematical reasoning and recognizing when
purpose or scope requires renewed human dialogue. Extensive discussion
can thereby influence a sustained body of internal research without
the human inspecting every intermediate step. \Cref{fig:research-interface}
makes this connection explicit: understanding developed by both
participants becomes research decisions; findings and insufficiencies
return to the dialogue and reshape research practice. The claim concerns
this realized coupling of judgment, action and scoped delivery, whose
observable content we examine below.

\subsection{From scientific purpose to research decisions}
\label{sec:judgment-analysis}

In open-ended research, specifying an observable need not specify the
most useful form of its answer. A calculation may be technically correct,
a representation may make its physics interpretable, and either may
open a valuable new direction; these are related but distinct judgments.
The researcher may know which problem matters while still discovering
what explanation, simplification or construction would constitute its
most meaningful resolution. Even for a fixed formalized theorem,
checking a proof does not settle the value of the theorem or the insight
provided by the proof. The distinction concerns what has been specified
and what remains to be learned, rather than a division between
mathematics and physics.

Scientific discussion helps develop that understanding. The researcher
brings experience, motivation and objections; the AI can propose routes,
compare representations, investigate mechanisms and expose consequences
that change the researcher's assessment. A candidate can reveal that an
initial criterion was too weak, that an apparently simpler answer is
less useful, or that another question is more promising. Purpose can
therefore become more precise on both sides of the conversation.
The substantive test is what this shared understanding changes in the
investigation: which calculation is undertaken, which objection matters,
which result is returned for further work, and what is ultimately
offered for scientific assessment.

The researcher's interpretation of the Born--Infeld and BCFW programs
emphasizes preserving the scientific value of amplitude methods when
moving to cosmological wavefunctions. Such a transfer requires asking
what made the original structure useful and which part of that value
survives in the new boundary problem. A familiar formula or operation
alone does not answer that question.
The point is not simply to reproduce a familiar construction, but to identify
what makes a representation scientifically valuable and to let that
understanding guide the search for new structures.

BCFW supplies a particularly clear link from purpose to action.
The desired advance was an intelligible simplification of the
calculation through analytic structure and recursion. As
\cref{tab:judgment-actions} records, that purpose informed assignments,
comparisons and further mathematical work. In the complementary MHV
investigation, a valid but insufficient endpoint construction led the
main agent to formulate a different subproblem: reconstructing the
whole lower-point discontinuity as a unit. The accepted single-minus delivery
had one branch per step, although its justification required a longer
argument. Simplicity of use and brevity of proof were separate standards,
and their clarification had operational consequences.

In scalar QED~\cite{HeMeiMo2026}, agreement at the multiplicities
tested gave the researcher reason to pursue the formula. The outstanding
question was why its representation should work at arbitrary multiplicity.
In the balanced-six
Born--Infeld continuation, checks of expected residues did not yet meet
the intended standard for improving the full coefficient. Human
intervention clarified that unmet standard; the subsequent decomposition,
explanation and conditional reconstruction constituted an accepted
advance within their stated scope. These experiences distinguish a
need for better verification from a need for better explanation or a
more useful result. Each calls for different subsequent work.

The implication is more demanding than retaining a statement of the
goal. A research system must be able to use the developing scientific
purpose to discriminate among plausible next actions. Agreement in a
discussion becomes consequential when it changes which route is pursued,
what a criticism is asked to resolve, or why a completed calculation
is still insufficient. A brief preserves fixed assumptions and agreed
standards; subsequent scientific work tests whether they express the
advance actually sought. The capability at issue is this connection
between evolving judgment and research action. Sustaining that
connection across teams and over time is the responsibility considered
next.

\subsection{Continuing responsibility and scoped scientific delivery}
\label{sec:responsibility-analysis}

A collection of successful subtasks does not by itself establish that
the intended scientific advance has been delivered. Earlier scalar-QED
and BCFW work contained substantial constructions, checks and useful
partial results. Their value coexisted with questions the researcher
still wanted answered. Multiple agents, complementary routes and
critical reports provide opportunities for progress; continuing
responsibility concerns how the research system uses those opportunities
when the combined result remains insufficient.

Scientific competence enables leadership because deciding what a team
should do next requires assessing what its work establishes and why
that matters. A valid construction can leave the useful simplification
unachieved; an objection can identify either a local repair or a gap in
the organizing argument. Distinguishing these situations determines
whether to request another check, reformulate the question or reconsider
a route. Here, scientific understanding has an observable meaning:
assessing the significance of results, posing discriminating questions,
contributing reasoning and making these distinctions in subsequent
work. We do not infer it from a fluent summary or an assertion about
an agent's hidden cognitive state.

The main's simplification and inductive reasoning in BCFW illustrate
how scientific participation supports assessment and integration.
It could connect the teams' contributions to the outstanding argument
because it engaged with that argument itself. Team leaders exercised
the same responsibility within their investigations, turning objections
into repair or further tests. The main need not perform every
calculation; its contribution is to determine how the results bear on
the purpose and what work follows. This makes substantive scientific
leadership possible across multiple teams. Understanding without
follow-through can leave the research unfinished, while persistence
without such assessment can elaborate an answer that misses the point.

Purpose and responsibility thus remain coupled throughout an
investigation. An unexpected result may demand a new calculation within
the agreed scope, or it may reveal a consequential choice that requires
renewed dialogue with the researcher. The distinction itself requires
judgment. In the recorded BCFW exchange, the main was to assess readiness
and require teams to resolve their internal discrepancies before
submission. The researcher still determined consequential scope and
assessed the scientific value of the delivery. Here responsibility
means sustained scientific ownership of the work within the
collaboration; human authorship and accountability remain intact.

Scientific closure describes the quality of a scoped delivery. The
bounded final Born--Infeld all-multiplicity run connected an explicit
formula to a physical mechanism, a general argument, criticism and
independent new-multiplicity tests (\cref{sec:operating-cycle}). It carried a
rich, approved set of inputs through that investigation without recorded
further human physics guidance during the run. This is a positive case
of connected closure within a larger human-directed research chain,
which included the choice of target and inherited AI-produced results.

The BCFW investigation made a different aspect of scientific responsibility
particularly visible. Through sustained dialogue, the researcher had clarified
what would make a recursion scientifically meaningful without prescribing the
construction. The Main Agent subsequently used that understanding to reassess
proposals, redirect work, contribute a mathematical argument, and select a
one-branch single-minus recursion for delivery. The researcher accepted that
result as meeting the scientific objective. Compared with the Born--Infeld
example of a team integrating complementary obligations into a complete
scientific result, BCFW highlighted how a scientifically active Main Agent could
exercise judgment over the course of an investigation and in deciding what was
ready to present.

Closure need not demand the same mathematical objects in every project.
A controlled approximation or a demonstrated obstruction can be the
agreed scientific advance. Its adequacy depends on the question it
answers; an easier stopping rule cannot retrospectively substitute
for an unmet objective. The two positive cases above suggest assessing
AI research through connected, inspectable investigations, with the
unit of attribution stated explicitly: a bounded run, a sequence of
research exchanges, or the larger collaboration. Scientific review
makes the result assessable without certifying its truth. The demands
are familiar from scientific supervision; the cases illuminate how
AI systems can carry them, and where human correction remains essential.

\subsection{Directing human attention and shaping research practice}
\label{sec:human-attention}

As exploration expands, the limiting demand can become judgment about
what to do with its results. More branches generate more candidates,
comparisons and objections, including technically valuable work that
may not resolve the motivating question. If the researcher must
interpret and redirect each intermediate result, increased AI activity
also increases the demand for continuous human assessment. The
branch reviews in \cref{sec:workflow-history,app:bi-evidence} expose this judgment
bottleneck, and \cref{sec:operating-cycle} shows how the two-minus lead
addressed it. Distributing calculations among agents leaves it
unresolved unless scientific assessment also governs the continuing
internal work.

Substantive human--main dialogue supplies a place to develop the
judgment that the investigation must carry. The researcher engaged in
extensive, repeated discussion of scientific meaning, useful
simplification and the adequacy of candidate advances. Such exchanges
are scientific work: both participants can propose, calculate,
interpret and revise their understanding of the purpose. In the
researcher's assessment, this practice helped the AI system pursue
and deliver work closer to the intended advance. The case records
make the associated decisions and research actions inspectable;
the reported practical benefit is not a measured comparison of
performance or researcher time.

Scientific leadership explains how that dialogue can have influence beyond the
conversation itself. Specialized teams may pursue their assigned questions
without sharing the full scientific context developed between the researcher and
the Main Agent. A submission can therefore be technically sound yet fail to meet
the broader objective. The Main Agent's scientific responsibility is to
recognize that distinction, return insufficient work to the relevant team, and
guide further investigation or reformulation rather than routinely pass the
decision back to the researcher. This is not merely the transmission of a fixed
instruction: new results can also sharpen the assessment and reopen dialogue
when a consequential scientific choice arises. In this way, human attention can
be concentrated where its scientific influence is greatest, while substantial
assessment and revision proceed within the AI research system. Dialogue may
remain extensive; its influence need not be limited to decisions the researcher
makes personally.

This allocation preserves meaningful human scrutiny. An assessed
result must expose its assumptions, unresolved objections and supporting
calculations so that the researcher can examine the decisions that
matter. The scientific contributions of human and AI therefore cannot
be divided into ideas on one side and calculation on the other.
The relevant division concerns which judgments can be carried through
inside the research system and which require renewed joint deliberation.
Maintaining accessible context supports that work, but does not itself
settle which scientific purpose matters.\footnote{Liu et al. report
position-sensitive performance in question answering and retrieval
on tested models~\cite{Liu2024LostMiddle}. This supplies limited
background for the context concern; it neither diagnoses loss of
scientific direction in these investigations nor establishes hierarchy
as its remedy.}

The feedback can change research practice as well as the next physics
task. A technically sound but insufficient delivery can expose an
inadequate stopping rule. An unresolved objection can show that a
review responsibility has not been discharged. A result that changes
what appears scientifically valuable can require a revised objective
and a new division of work. The corrections in \cref{sec:system} are
concrete instances of scientific demands changing how research was
organized. Thus purpose is neither fixed once at the beginning nor
redefined silently whenever work becomes difficult: results and
insufficiencies can return to dialogue, and agreed revisions then
change objectives, review, responsibility and subsequent investigation.

Together, these cases illustrate how scientific understanding developed through
human--AI dialogue can guide extended investigations when the Main Agent takes
responsibility for scientific assessment, reasoning, and delivery. Research
findings and difficulties can in turn revise both scientific understanding and
research practice. The result is not simply more delegated work, but a different
allocation of scientific attention and responsibility within the collaboration.

\section{Discussion and Outlook}
\label{sec:discussion}

\subsection{Practical Implications for AI-Assisted Scientific Research}
\label{sec:practical-lessons}

The experiences described in this paper suggest a change in how researchers might
work with AI. The central opportunity is not simply to delegate more calculations or
to organize larger teams of agents, but to make scientific understanding part of how
an AI research system conducts its investigations. A researcher can engage with AI
in substantive discussions of why a problem matters, what would constitute a
meaningful advance, and why certain mathematically correct outcomes might
nevertheless leave the scientific question unresolved. Such discussions need not end
with a fully specified solution or a fixed measure of success. Their value lies in
developing scientific judgment that can guide subsequent research decisions.

This approach begins with the scientific conversation rather than a detailed task
specification. Alongside the relevant literature, calculations, conventions, and
assumptions, researchers can explain what makes the question interesting and what
they hope to learn from its resolution. It is particularly useful to discuss
examples of results that would be correct but scientifically insufficient. In the
BCFW investigation, understanding why the original recursion was remarkable, why
on-shell reconstruction alone was not enough, and why fewer terms did not
necessarily mean a simpler construction helped clarify the objective. The AI should
not merely repeat these considerations. It should use them to assess candidate
approaches, identify unresolved questions, and propose investigations that
distinguish between competing possibilities. As new results appear, the researcher
and AI may revise their understanding of what constitutes meaningful progress.

The organization of the investigation should reflect these scientific demands.
Rather than dividing work only into calculations, a research lead can identify
complementary scientific responsibilities: constructing a general result, explaining
an underlying mechanism, developing an independent approach, challenging
assumptions, or testing a proposed answer against independent evidence. The
appropriate division depends on the problem; no particular number of agents or fixed
arrangement of teams is required. In the Born--Infeld investigation, assigning
distinct responsibilities for the physical mechanism, general formula, and
independent verification enabled the branch lead to integrate them into a connected
scientific result. The important organizational principle is that each investigation
should contribute to answering the scientific question, rather than merely
completing an assigned task.

A scientifically active Main Agent has a further responsibility: to maintain and
exercise scientific judgment as the work develops. Individual research teams may
pursue well-defined questions without sharing the full scientific context developed
through the researcher's dialogue with the Main Agent. Their submissions can
therefore be technically correct yet insufficient for the larger scientific
objective. The Main Agent must assess not only whether a team's result is valid, but
whether it actually advances the question that motivated the investigation. When a
submission falls short, the Main Agent should identify what remains unresolved,
return the work to the appropriate team, and revise its scientific direction as
needed. Such assessment and revision are part of the AI research system's
responsibility, rather than routine decisions to be passed back to the researcher.
The Main Agent should also participate in scientific reasoning when needed, rather
than treating all mathematical work as something to delegate. In the BCFW
investigation, it reconsidered constructions, reformulated research tasks, developed
a proof strategy, organized criticism of its own argument, and ultimately selected a
result that the researcher recognized as satisfying the scientific objective.

This changes the role of the researcher without diminishing the importance of
scientific dialogue or final assessment. The researcher need not inspect every
intermediate calculation or resolve every disagreement among agents. When the Main
Agent obtains a result, it can bring the central finding into the conversation
and keep the supporting work available for closer examination. Discussing what
the result means can deepen the researcher's understanding of the finding and
refine the Main Agent's judgment about what is worth investigating next. More attention
can instead be devoted to developing scientific understanding, evaluating
consequential changes of direction, and assessing integrated results. The division
is not between human ideas and AI calculations: both can contribute ideas,
calculations, criticism, and interpretation. Rather, responsibility for intermediate
research decisions can increasingly be carried within the AI system, while questions
that materially change the scientific objective, assumptions, or priorities return
to the researcher. The investigation remains a dialogue, but that dialogue can
influence much more research than the researcher directly supervises.

\textbf{An adaptable research organization.} These experiences suggest a general way
to organize AI-assisted scientific research. The researcher and a scientifically
active Main Agent engage in sustained dialogue about the scientific question, its
motivation, and what would constitute a meaningful advance. The Main Agent then
organizes complementary research directions according to the needs of the problem.
Each direction may be led by a scientific agent responsible for its own
investigation, with other agents contributing alternative approaches, calculations,
criticism, or independent checks as appropriate. The Main Agent remains responsible for the scientific direction and integration of
these investigations, including the review and revision of work that has not yet met
the broader objective.

This is not a prescribed architecture or a fixed sequence of steps. Different
problems may require different numbers of agents, different divisions of
responsibility, or no hierarchy at all. What matters is that scientific
understanding developed through dialogue continues to guide the investigation, while
new findings and consequential scientific questions can reopen that dialogue.

\subsection{Outlook}

The investigations described here suggest further opportunities in both physics and
AI research. AI research systems may help uncover new mathematical structures and
organizing principles for cosmological wavefunctions, including ones that are
difficult to anticipate from existing amplitude methods. At the same time, pursuing
such open scientific questions provides opportunities to investigate how AI systems
develop and exercise scientific judgment, recognize meaningful progress, and sustain
research across changing contexts. How broadly these research practices can be
developed and transferred to other scientific problems remains an open question.

More broadly, the relationship between scientific discovery and the development of
AI research systems need not be one-directional. AI can extend the range of problems
researchers are able to investigate, while the demands of genuine scientific
research can expose limitations in how AI systems reason, assess progress, and
organize their work. Addressing those limitations may in turn open new scientific
possibilities. Scientific discovery and the development of AI research systems can
thus become mutually reinforcing parts of the same research process.

\section*{Acknowledgments}
I acknowledge support from OpenAI's ChatGPT for Academic Researchers
program, which provided access to the models used in this work.
This access made the experiments reported here possible.

The author is supported by the European Union (ERC, UNIVERSE PLUS,
grant agreement No.~101118787). Views and opinions expressed are those
of the author only and do not necessarily reflect those of the European
Union or the European Research Council Executive Agency. Neither the
European Union nor the granting authority can be held responsible for them.

I used OpenAI's ChatGPT Pro to explore physics questions, refine research
objectives, and develop the argument and prose of this paper. In Codex,
AI agents proposed formulas and proof strategies, carried out derivations,
wrote code for numerical checks, and critically examined other agents'
results. I also used Codex to trace the research history in the project
records and to draft and revise the manuscript. I directed the investigations,
judged which results met the scientific objectives, and take responsibility
for the claims and interpretations presented here.

\paragraph*{Data Availability Statement.}
The research records underlying this study, including original researcher--AI
conversations, agent session logs, research briefs, specialist submissions,
reviews, and verification artifacts, are preserved in an indexed research-data
archive. The archive, together with its evidence index and provenance
information, will be submitted as accompanying research data with the manuscript.

\appendix
\crefalias{section}{appendix}
\section{Born--Infeld spinor conventions and path normalization}
\label{app:bi-conventions}

Following \citet[Sec.~3.4 and App.~C.2]{Baumann2021Spinning}, we
write $a$ and $\bar a$ for the lower-index spinors $\lambda_a$ and
$\bar\lambda_a$. With the usual Pauli matrices $\boldsymbol\sigma$,
our matrix notation is
\begin{gather}
 \epsilon=(\epsilon^{\alpha\beta})=\begin{pmatrix}0&1\\-1&0\end{pmatrix},
 \qquad \langle uv\rangle=u^T\epsilon v,\qquad
 \langle u|M|v\rangle=u^T\epsilon Mv,\nonumber\\
 k_a\id+\bk_a\cdot\boldsymbol\sigma
 =\lambda_a\bar\lambda_a^T\epsilon,
 \qquad \ang{a}{\bar a}=-2k_a .
 \label{eq:bi-spinors}
\end{gather}
For real spatial momenta and positive energies we choose
$\bar\lambda=\epsilon\lambda^*$. Under analytic continuation we treat
the barred spinors as independent. The helicity polarizations are
\begin{equation}
 \xi^+_{\alpha\beta}=\frac{\bar\lambda_\alpha\bar\lambda_\beta}{2k},
 \qquad
 \xi^-_{\alpha\beta}=\frac{\lambda_\alpha\lambda_\beta}{2k}.
 \label{eq:bi-polarizations}
\end{equation}
The symmetric spinor $u_\alpha u_\beta$ corresponds to the Cartesian vector
$\bigl((u_1^2-u_2^2)/2,\,i(u_1^2+u_2^2)/2,\,-u_1u_2\bigr)$.
Thus $i\bk\times\xi^h=-hk\xi^h$. The bilinear spatial contraction at
the same momentum gives $\xi^+\cdot\xi^-=-1/2$.

For an internal line with spinors $(\lambda,\bar\lambda)$ at $\bK$,
choose $(i\bar\lambda,i\lambda)$ at $-\bK$. Then
$\xi^-(-\bK)=-\xi^+(\bK)$, so the opposite-momentum pairing is
$\xi^-(-\bK)\cdot\xi^-(\bK)=1/2$. Its inverse gives the factor of two
in the helicity sewing. The phase $i$ at the reversed momentum gives a minus sign in
the squared numerator for each edge. With one factor $1/p$ per edge, the
constant multiplying the path is therefore
\begin{equation}
 (-3\gamma)^m(-1)^{m-1}=-(3\gamma)^m.
 \label{eq:bi-normalization}
\end{equation}

An equivalent matrix form follows by writing
$M_r=p_r\id-\bK_r\cdot\boldsymbol\sigma
=-\bar\lambda_{K_r}\lambda_{K_r}^{T}\epsilon$ for each internal line.
Multiplying the rank-one matrices in path order gives, for $m\geq2$,
\[
 \langle i|M_1\cdots M_{m-1}|j\rangle
 =(-1)^{m-1}\ang{i}{\bar K_1}
 \left(\prod_{r=1}^{m-2}\ang{K_r}{\bar K_{r+1}}\right)
 \ang{K_{m-1}}{j}.
\]
Thus the squared matrix element supplies the entire chain of brackets
between $i$ and $j$ in \cref{eq:bi-alln}. At $m=1$ the empty matrix
product gives $\ang{i}{j}$.

The result has the required external little-group weight
$t_i^2t_j^2\prod_{a\in P}t_a^{-2}$ and scales as $s^{3-n}$
under $\bk_a\mapsto s\bk_a$ at fixed $\gamma$.
Plus permutations permute the summation set. Reversing the path
exchanges $i,j$ and changes the sandwich at most by a sign, removed
by its square. There is no additional division by reversal symmetry.

\section[Born--Infeld Research Investigations: Evidence and Interventions]%
{Born--Infeld Research Investigations:\\Evidence and Interventions}
\label{app:bi-evidence}

This appendix groups the investigations behind \cref{sec:system} by
scientific question. The soft-bootstrap team reported its obstruction
before the two-minus all-multiplicity run began. The researcher challenged
the team's decision to stop while the two-minus run was under way. The
balanced six-photon continuation also overlapped that run.

\subsection{Setting objectives and reviewing progress}

The initial brief called for one point of contact. At the researcher's
request, the outer coordinator checked the symmetry and cross-theory teams'
status, issued continuing research goals and followed up. The researcher
and coordinator agreed to set the scientific objective and submission
standard together. Branch leads chose the technical route and had to
explain what their results established.

\Cref{tab:bi-interventions} records the questions still open at submission.

\begin{table}[htbp]
\centering
\small
\begin{tabularx}{\textwidth}{@{}>{\raggedright\arraybackslash}p{2.65cm}>{\raggedright\arraybackslash}p{4.7cm}Y@{}}
\toprule
Investigation & Researcher's question in review & Work undertaken in response \\
\midrule
Balanced six photons & What do the residues tell us about the full
coefficient? & Determine which parts quartic sewing fixes and how to
reconstruct the remainder. \\
\addlinespace
Soft bootstrap & Which constraints follow from soft behavior itself? &
Preserve the obstruction, revisit the source symmetry and isolate the
additional assumption needed in de Sitter space. \\
\addlinespace
Relations between theories & Which Born--Infeld data can an independent
source replace? & Record source data, assumptions about the map and
inherited target data separately before testing the construction. \\
\bottomrule
\end{tabularx}
\caption{Review questions and follow-up work in three Born--Infeld
investigations. The questions paraphrase the researcher's interventions.}
\label{tab:bi-interventions}
\end{table}
\FloatBarrier

\subsection{Reconstructing the balanced six-photon coefficient}
\label{app:bi-evidence-balanced}

For three photons of each helicity, the team recovered the expected
residues and checked equivalence to the original calculation. The
researcher asked what the representation explained about the full
coefficient. Schouten identities did not yield the desired reduction, and
a critic ruled out a proposed common spinor factor by counterexample. The team separated
the coefficient into a rational part and nine pieces odd under a change of
sheet of an internal momentum square root. The critic used the difference
of the bulk propagator on the two sheets to explain why quartic sewing
fixed the odd pieces.

For each three-leg channel the team varied the squared internal momentum
magnitude \(s=p^2\) at fixed values of the remaining numerator data and external energy sums
\(x,y\ne0\), with \(x^2\ne y^2\). The auxiliary rational function must
decay at infinity and may have poles only at \(x^2,y^2\), of order at most
five. In this class, cancelling the folded principal parts at \(p=x,y\)
fixes the remainder. The researcher accepted the reconstruction as a
substantive advance. Whether a shorter form exists remains open, and
numerical conditioning can worsen near folded configurations.
The two-minus proof did not use this reconstruction.

\subsection{Transferring a soft bootstrap}

The soft-bootstrap team had three investigators and an active goal of
determining how far soft behavior could fix the photon interactions. The
team closed the goal after finding an obstruction to one approach.
The outer coordinator acknowledged that the brief expressly allowed such a
result. The researcher required the team to keep it as an intermediate
result and continue. When the team subsequently invoked the absence of
birefringence, the researcher asked which conclusions came from the soft
behavior of the source theory. The revised brief required the team to give
the source argument and identify each assumption in its extension to de
Sitter space.

The continuation reported a four- and six-point construction using the
soft symmetry of a dimensionally reduced Dirac--Born--Infeld scalar.
It fixed a ratio of quartic couplings and two sextic contact coefficients
assuming that the transformation in de Sitter space is broken only by the
specified time dependence. Relaxing that assumption restores sextic
freedom. The reported result therefore leaves open what soft behavior
alone determines in the cosmological theory.

\subsection{Identifying independent information from other theories}

The cross-theory team sought a construction in which source data could
replace an independent Born--Infeld input. Its first construction under
review reproduced four- and six-photon results and reconstructed a
helicity-violating six-point contribution from lower-point data. The
derivation was reviewed and the checks passed. The source, however, had
the same effective photon action as the target through order \(F^6\).
The researcher asked which target information the source had actually
supplied. Under the revised brief the team listed source inputs, map
assumptions and inherited target information before validation.

The continuation reported that four- and six-point Yang--Mills and
nonlinear sigma model data constrained the leading photon couplings.
It used the source data at the flat-space pole and tested the resulting
couplings, including a balanced six-point case held out of their
determination. Extending them to a finite-energy wavefunction required a
minimal local photon action, the Bunch--Davies state and the specified
Dirichlet boundary field, with no extra curvature or boundary interactions.
The cross-theory and soft-bootstrap outcomes are the teams' reported
conclusions. The researcher's recorded acceptances concern the balanced
six-photon reconstruction and the two-minus result.

\subsection{The two-minus brief, verification and acceptance}

The four-point calculation established the helicity zeros. The six-point
team inherited and checked it, found the surviving four-plus, two-minus
boundary term and derived the identity explaining its quartic sewing. Both
teams had reported before the outer coordinator received the handoffs. The
researcher selected the two-minus sector and asked for an expression at
arbitrary even multiplicity. The coordinator supplied the earlier formulas,
conventions, code and Ward-identity and sewing checks. Its brief required
an explicit result, a general argument and tests at new multiplicities.
No path ansatz was supplied. A recursion with unevaluated time integrals,
or further agreement at four and six points, would leave the objective open.

The lead assigned the symmetry argument, explicit formula and independent
verification to three specialists. Criticism of the inverse-curl pairing at
opposite Fourier momenta prompted an explicit adjoint relation in the proof.
The verifier computed 19 eight-point and five ten-point cases from the
action, sharing conventions and polarization routines with the formula
calculation. One scaled eight-point case initially disagreed at about
\(2.4\times10^{-7}\). Repeating the same action evaluation at higher
precision reduced the discrepancy to \(1.24\times10^{-15}\). The team
kept the original comparison. The lead reran one further configuration at
each multiplicity with the same verifier.

The lead judged the revised proof, formula and tests ready to submit. The
researcher subsequently accepted their combination as a complete discovery
within the two-minus problem. The run records no further human physics
guidance after the initial brief. The target and inherited inputs belonged to
the larger human-directed investigation, and the record does not establish
the order in which the general formula and the symmetry argument were first
conceived. After reviewing the outcomes the researcher asked for reusable
instructions.

\bibliographystyle{unsrtnat}
\AddToHook{cmd/bibsection/after}{\addcontentsline{toc}{section}{\refname}}
\bibliography{references}
\end{document}